\documentclass[11pt]{article}
\pdfoutput=1

\usepackage[utf8]{inputenc}
\usepackage[T1]{fontenc}
\usepackage{lmodern}
\usepackage[margin=1in]{geometry}
\usepackage{microtype}
\usepackage{amsmath,amssymb,amsthm,mathtools,bm}
\usepackage{booktabs}
\usepackage[labelfont=bf,font=small,skip=6pt]{caption}
\usepackage{xcolor}
\usepackage{tikz}
\usetikzlibrary{arrows.meta,positioning,calc}
\usepackage{algorithm,flafter,needspace}
\usepackage[pdfencoding=auto,psdextra,colorlinks=true,linkcolor=blue!65!black,citecolor=teal!70!black,urlcolor=blue!65!black]{hyperref}
\usepackage[nameinlink,capitalize,noabbrev]{cleveref}

\theoremstyle{plain}
\newtheorem{theorem}{Theorem}[section]
\newtheorem{lemma}[theorem]{Lemma}

\theoremstyle{definition}

\theoremstyle{remark}

\newcommand{\algio}[2]{{\raggedright\textbf{Input}\enspace #1\par
  \textbf{Output}\enspace #2\par\smallskip}}
\newcounter{algstep}
\newenvironment{steps}{%
  \begin{list}{\textcolor{black!58}{\scriptsize\arabic{algstep}}}{%
    \usecounter{algstep}%
    \setlength{\leftmargin}{1.65em}%
    \setlength{\labelsep}{.65em}%
    \setlength{\topsep}{0pt}%
    \setlength{\itemsep}{1.5pt}%
    \setlength{\parsep}{0pt}%
  }%
}{\end{list}}

\newcommand{\e}{\varepsilon}
\providecommand{\doi}[1]{\href{https://doi.org/#1}{doi:\nolinkurl{#1}}}
\newcommand{\meb}{\operatorname{MEB}}
\newcommand{\rad}{\operatorname{rad}}

\title{Minimum Enclosing Balls in High Dimensions:\\Optimal Approximation Across Models}

\author{
Jeff Giliberti\thanks{University of Maryland, College Park. Email: \texttt{jeffgili@umd.edu}.}
\and 
MohammadTaghi Hajiaghayi\thanks{University of Maryland, College Park. Email: \texttt{hajiaghayi@gmail.com}.}
\and 
Morteza Monemizadeh\thanks{Eindhoven University of Technology. Email: \texttt{m.monemizadeh@gmail.com}.}
}

\date{\today}

\begin{document}
\maketitle
\begin{abstract}
We study the minimum enclosing ball (MEB) problem in high-dimensional Euclidean space under three
data models: insertion-only streaming, sliding windows, and fully dynamic updates. Our main result
establishes the optimal approximation threshold of \(2/\sqrt{\mathrm e}\approx 1.213061\) for MEB
in both the streaming and sliding-window models. For every fixed \(\varepsilon>0\), we give a
deterministic one-pass algorithm achieving a \((2/\sqrt{\mathrm e}+\varepsilon)\)-approximation
using space linear in the dimension and independent of the stream length.
Conversely, we prove that any randomized streaming algorithm achieving a factor strictly smaller
than \(2/\sqrt{\mathrm e}\) requires polynomial space, even for radius estimation on constant-spread
inputs in logarithmic dimension. This closes the gap between the
\((1+\sqrt2)/2\approx 1.207107\) lower bound of Agarwal and Sharathkumar [Algorithmica~'15] and the
\(1.22\) upper bound of Chan and Pathak [Computational Geometry~'14].

Our upper and lower bounds stem from a sharp geometric inequality relating the minimum enclosing
balls of nested point sets. A variational argument identifies the exact constant, while nearly
extremal configurations yield hard instances forcing any algorithm to use polynomial space.

We also give a deterministic fully dynamic data structure maintaining a
\((2/\sqrt{\mathrm e}+\varepsilon)\)-approximate MEB on \(n\) points in \(d\) dimensions with
\(O(d\varepsilon^{-3}\log n)\) worst-case update time and \(O(dn)\) space. This improves upon the randomized
\(1.22\)-approximation of Chan and Pathak. The key idea is to
maintain averages of squared distances that remain valid under deletions and compose across the
data structure without accumulating approximation error.
\end{abstract}

\section{Introduction}

The \emph{minimum enclosing ball} (MEB) of a point set is the smallest Euclidean ball that contains all the points. Computing or approximating this ball is a fundamental problem in computational geometry, with applications in high-dimensional data analysis and optimization. 
For a static point set, the MEB admits small coresets: it can be approximated arbitrarily well using a number of points that depends on the desired accuracy but not on the dimension or the input size~\cite{bhi,bc}. In particular, B{\u a}doiu and Clarkson~\cite{bc} gave \(O(1/\varepsilon)\)-size coresets for enclosing balls, together with simple iterative approximation algorithms. This suggests that a small summary should also suffice when points arrive in a stream. 

However, the streaming setting introduces a fundamental difficulty: the points that determine the final MEB need not be the ones that determine the MEB at earlier times. In particular, a point that lies far inside the current ball may become important when later points change its center. Thus, an algorithm must decide what information to retain without knowing the future input. This distinction between static coreset size and the information needed to maintain a summary online is central to our results.

In this paper, we study the MEB problem under three models of evolving data: insertion-only
streams, sliding windows, and fully dynamic updates.

\paragraph*{Insertion-only streams.}
In the insertion-only streaming model, points arrive one at a time in a single pass, and the
algorithm must maintain an approximate enclosing ball using space independent of the stream length
and linear (or polynomial) in the dimension~\(d\). Agarwal and Sharathkumar~\cite{as} introduced a
sequence of enclosing balls (a \emph{blurred ball cover}) achieving a
\((1+\sqrt{3})/2+\varepsilon\approx 1.366+\varepsilon\) approximation, and proved a lower bound
approaching \((1+\sqrt{2})/2\approx 1.207107\) for sublinear-space streaming algorithms. Chan and
Pathak~\cite{cp} sharpened the analysis of this sequence via a computer-assisted four-ball
optimization, bringing the upper bound below~\(1.22\). Halld\'orsson, Matsakis, and
Vesel\'y~\cite{hmv} gave a deterministic guarded ball cover storing
\(O(\varepsilon^{-2}\log(1/\varepsilon))\) points with a \(1.22+\varepsilon\) approximation.

\paragraph*{Sliding windows.}
In the standard sliding-window model of Datar, Gionis, Indyk, and Motwani~\cite{dgim}, only the
\(N\) most recent arrivals remain in the window, and the oldest points expire as new ones arrive.
Expiration adds a further obstacle: points supporting an earlier enclosing ball may leave the
window while other covered points remain. Wang, Li, and Tan~\cite{wlt} gave a
\((\sqrt{2}+\varepsilon)\)-approximation using space proportional to \(\sqrt{N}\) (up to accuracy
and spread factors), and a second algorithm achieving factor \(9.66+\varepsilon\) in space
independent of~\(N\). Kim~\cite{kim2020euclidean} improved the \(N\)-independent bound to
\(3+\varepsilon\), with logarithmic dependence on the spread and without requiring an advance
spread bound. When expiration times are announced upon arrival in arbitrary order, Blank
et~al.~\cite{expiry} obtained a \((1+\sqrt{3}+\varepsilon)\)-approximation.

\paragraph*{Fully dynamic updates.}
In the fully dynamic model, points can be both inserted and deleted. Unlike streaming algorithms, a
fully dynamic data structure may store the entire current point set, and the challenge is to
support updates rapidly while preserving a strong approximation even against adversarial deletions.
Chan and Pathak~\cite{cp} gave a randomized \(1.22\)-approximation using \(O(dn)\) space and
\(O(d\log n)\) expected amortized update time against an \emph{oblivious} update sequence. Against
an adversary that observes past randomness, Banihashem et~al.~\cite{bgghjm25} obtained
a randomized factor-\(2\) approximation with worst-case update time polynomial in~\(d\) and
polylogarithmic in the update horizon.

\paragraph*{Open questions.}
Several natural questions have remained open across these three models. First, for
insertion-only streams, what is the exact limiting approximation factor achievable in
stream-length-independent space, closing the gap between \((1+\sqrt{2})/2\approx 1.207107\) and
\(1.22\)? Second, can
sliding windows match the optimal insertion-only threshold? Finally, in the fully dynamic setting,
can a data structure improve upon the \(1.22\) barrier while simultaneously removing randomization,
amortization, and oblivious-adversary assumptions?

\subsection{Results across models}
We resolve all three questions and identify the sharp approximation threshold
\[
\kappa=\frac{2}{\sqrt{\mathrm e}}\approx 1.213061
\]
governing both insertion-only streams and sliding windows, while also matching this limiting factor
deterministically in the fully dynamic model.

Each of our algorithms maintains an explicit ball (center and radius) containing all current points
in \(\mathbb R^d\) whose radius is at most \(\kappa+\varepsilon\) times the optimum. Our
results across the three models, summarized alongside prior work in Table~\ref{tab:results}, are as
follows.

\begin{itemize}
\item \textbf{Insertion-only streams.}
For every \(\varepsilon\in(0,1]\), we give a deterministic one-pass algorithm achieving a
\((\kappa+\varepsilon)\)-approximation using \(O(d\varepsilon^{-2}\log(1/\varepsilon))\) space
and \(O(d\varepsilon^{-6}\log(1/\varepsilon))\) worst-case update time, with no restriction on
the spread (Theorem~\ref{t:insert}). This improves upon the \(1.22\) upper bounds of Chan and
Pathak~\cite{cp} and Halld\'orsson, Matsakis, and Vesel\'y~\cite{hmv} while matching the space
dependence of~\cite{hmv}.

\item \textbf{Sliding windows.}
Let \(N\) be the window length, and let \(\alpha\) denote the spread, the ratio between the largest
and smallest positive pairwise distances among all points seen so far. For an absolute constant
\(C\), we develop a deterministic one-pass algorithm achieving a
\((\kappa+\varepsilon)\)-approximation using
\(O(d(\log\alpha)(C/\varepsilon)^{C/\varepsilon})\) space
(Theorem~\ref{t:headline}). Thus sliding windows attain the same limiting threshold \(\kappa\) as
insertion-only streams, improving on prior \(N\)-independent
bounds~\cite{wlt,kim2020euclidean,expiry} with exponential dependence on~\(1/\varepsilon\).

\item \textbf{Matching streaming lower bound.}
For every fixed approximation factor \(\gamma\in[1,\kappa)\), we show that any randomized one-pass
streaming algorithm achieving factor \(\gamma\) with success probability at least \(2/3\) requires
\(N^{\Omega_\gamma(1)}\) space, even when it only estimates the MEB radius
(Theorem~\ref{t:hard}). The hard instances consist of \(N\) points with constant spread and
rational coordinates in dimension \(O_\gamma(\log N)\). Since all \(N\) points lie in the first
full window, the bound applies to both insertion-only streams and sliding windows, raising the
\((1+\sqrt{2})/2\) lower bound of~\cite{as} to \(\kappa\) and establishing \(\kappa\) as optimal
for both models.

\item \textbf{Fully dynamic updates.}
For a set of \(n\) points, we design a deterministic data structure maintaining a
\((\kappa+\varepsilon)\)-approximate MEB using \(O(dn)\) space and
\(O(d\varepsilon^{-3}\log n)\) worst-case update time (Theorem~\ref{t:dynamic}). Because the
structure is deterministic and worst-case, these bounds hold against arbitrary adaptive update
sequences. This simultaneously improves upon the randomized \(1.22\)-approximation of~\cite{cp}
(expected amortized, oblivious adversary) and the randomized factor-\(2\) approximation
of~\cite{bgghjm25} (adaptive adversary).
\end{itemize}

\begin{table}[ht]
\centering
\caption{Selected approximation factors for MEB (\(\kappa=2/\sqrt{\mathrm e}\approx 1.21306\)).
Streaming and sliding-window bounds use length-independent space.}
\label{tab:results}
\small
\setlength{\tabcolsep}{6pt}
\begin{tabular}{@{}llccc@{}}
\toprule
\textbf{Reference} & \textbf{Type} &
\textbf{Streaming} &
\textbf{Sliding window} &
\textbf{Fully dynamic}\\
\midrule
Agarwal and Sharathkumar~\cite{as} & Lower bound & \(1.207\) & \(1.207\) & ---\\
\textbf{Our results} & \textbf{Lower bound} & \(\boldsymbol{\kappa}\) & \(\boldsymbol{\kappa}\) & ---\\
\midrule
Agarwal and Sharathkumar~\cite{as} & Det. & \(1.366+\varepsilon\) & --- & ---\\
Chan and Pathak~\cite{cp} & Det. / Rand. & \(<1.22\) & --- & \(1.22\) (amort.)\\
Halld\'orsson et~al.~\cite{hmv} & Det. & \(1.22+\varepsilon\) & --- & ---\\
Wang et~al.~\cite{wlt} & Det. & --- & \(9.66+\varepsilon\) & ---\\
Kim~\cite{kim2020euclidean} & Det. & --- & \(3+\varepsilon\) & ---\\
Blank et~al.~\cite{expiry} & Det. & --- & \(1+\sqrt{3}+\varepsilon\) & ---\\
Banihashem et~al.~\cite{bgghjm25} & Rand. & --- & --- & \(2\) (adapt.)\\
\textbf{Our results} & \textbf{Det.} & \(\boldsymbol{\kappa+\varepsilon}\) & \(\boldsymbol{\kappa+\varepsilon}\) & \(\boldsymbol{\kappa+\varepsilon}\)\\
\bottomrule
\end{tabular}
\end{table}

\subsection{Our approach and techniques}\label{s:overview}

The three algorithms and the lower bound rely on a common geometric
property of minimum enclosing balls. As points are added to a set,
the center of its minimum enclosing ball cannot move arbitrarily far:
\emph{any movement of the center must be accompanied by an increase in the
radius.} We first explain this property and then show how it is used
under three update models: insertion-only streams, sliding windows
with expiration, and fully dynamic updates. 

The complete proof of the sharp enclosure inequality and its supporting lemmas appear in Section~\ref{sec:packing}. The insertion-only streaming algorithm, sliding-window algorithm, lower bound, and fully dynamic data structure are presented in Sections~\ref{s:insert},~\ref{s:fifo},~\ref{s:hard}, and~\ref{s:dynamic}, respectively.

Let \(P\subseteq Q\) be two nonempty point sets, and
let \(B(c_P,s_P)\) and \(B(c_Q,s_Q)\) be their respective minimum
enclosing balls. In Lemma~\ref{l:minball}, we show that
\[
    \|c_P-c_Q\|^2\leq s_Q^2-s_P^2.
\]
In other words, the squared distance between the two centers is at
most the increase in the squared radii. The two balls themselves
need not be nested: the new minimum enclosing ball may move in any
direction. Nevertheless, the inequality above limits how far its
center can move. 
This leads to a geometric question that is central to our analysis:
\emph{How large a ball is sufficient to contain an entire collection
of minimum enclosing balls whose centers satisfy this pairwise
constraint?} We study this question independently of any particular
algorithm.

\paragraph*{A sharp bound for enclosing many minimum balls.}

Consider a finite collection of balls
\(B(c_1,s_1),\ldots,B(c_k,s_k)\), with radii at most one, satisfying
\[
    \|c_i-c_j\|^2\leq |s_i^2-s_j^2|
    \qquad\text{for all }i,j.
\]
Our goal is to bound the radius of a single ball that contains all
these balls.

We analyze the smallest enclosing ball of this collection using a
weighted formulation. At an optimal solution, only balls touching
the boundary of the enclosing ball need to be considered. We assign
probability weights to these boundary balls and view the radius of
a randomly selected ball as a random variable \(X\in[0,1]\). Its
\emph{survival function} (tail probability) is the nonincreasing
function
\[
    m(x)=\Pr[X\geq x],\qquad x\in[0,1],
\]
which starts at \(m(0)=1\) and gives the total weight assigned to
balls of radius at least \(x\).

This representation lets us express the relevant weighted
quantities in terms of \(m\). Fix a candidate enclosing radius
\(\rho\in[1,2]\). Combining these expressions with the pairwise
constraints on the centers yields a sufficient condition for all
balls to fit inside a single ball of radius~\(\rho\): it suffices
that the enclosing-ball criterion
\[
    D_\rho(m)=
    \rho^2+\int_0^1
    \bigl(2x\,m(x)^2-2\rho m(x)\bigr)\,dx
    \geq 0
\]
hold for every survival function \(m\) on \([0,1]\). The
derivation of \(D_\rho\) and its exact role in bounding the
enclosing radius appear in Section~\ref{sec:packing}.

We next ask how small \(D_\rho(m)\) can be. For each fixed
\(x\in(0,1]\), the integrand is a quadratic function of \(m(x)\),
and its minimum over \(0\leq m(x)\leq 1\) is attained at
\[
    m_*(x)=\min\left\{1,\frac{\rho}{2x}\right\}
    \quad\text{for }x\in(0,1],
    \qquad m_*(0)=1.
\]
This function is a valid survival function: it stays at one up to
\(x=\rho/2\) and then decreases as \(x\) increases. Intuitively,
it describes the radius distribution that makes the integral as
small as possible. Substituting \(m_*\) into \(D_\rho\) gives
\[
    D_\rho(m_*)=
    \frac{\rho^2}{4}
    \left(1-2\ln\frac{2}{\rho}\right).
\]
This quantity is nonnegative exactly when
\(\rho\geq \kappa=2/\sqrt{\mathrm e}\).
Therefore, the criterion holds for every admissible survival
function once \(\rho\) reaches \(\kappa\), giving an enclosing
radius of at most \(\kappa\) for every finite collection
satisfying the pairwise-motion constraint.

To show that the bound is sharp, we construct configurations in
which every pairwise constraint is attained with equality. We order
the radii so that \(s_1\leq\cdots\leq s_k\), start from an
arbitrary center \(c_1\), and choose the remaining centers
successively: at each step \(j\ge 2\), we move from \(c_{j-1}\) in a
direction perpendicular to all previous movements, with length
\(\sqrt{s_j^2-s_{j-1}^2}\). Since these movements are mutually
orthogonal, the squared distance between any two centers is the
sum of the squared lengths of the intervening movements.
Consequently, for every \(i<j\), we have
\(\|c_i-c_j\|^2=\sum_{\ell=i+1}^{j}(s_\ell^2-s_{\ell-1}^2)=s_j^2-s_i^2\).

Thus, every pairwise constraint is tight. By choosing the radii
according to the extremal distribution identified above, this
construction shows that no smaller universal enclosing-radius
bound is possible. Hence, \(\kappa=2/\sqrt{\mathrm e}\) is sharp
for the abstract pairwise-motion constraint. The construction
applies to any finite number of balls in sufficiently high
dimension.

\paragraph*{A small summary of an insertion-only stream.}

Our streaming algorithm does not store all points that have arrived in the
stream. Instead, it represents each group of points by two
quantities: its weighted mean \(c\) and its variance \(s^2\), which
measures how spread out the points are around their mean. These
two quantities are enough to calculate the average squared distance
from the points in the group to any proposed center \(v\):
\[
    g(v)=s^2+\|v-c\|^2.
\]
Thus, the algorithm can evaluate this average distance without
storing the individual points.

A useful property of this representation is that we can combine
several summaries and obtain another summary of the same form.
Consequently, when a new point arrives, the algorithm can update
its representation by combining the summary of that point with
the summaries already maintained. If the new point lies outside
the regions currently represented by these summaries, the
algorithm performs an iterative optimization step to construct
a new summary. This step controls the squared-distance values
of the summaries being combined, which in turn limits the
movement of their representative centers. This allows us to use
the geometric inequality established above.

The streaming algorithm also needs to prevent the number of summaries from
growing too large. It does so by discarding summaries associated
with sufficiently small balls. This is safe because the centers
of these small balls remain close to the first input point, so
their expanded balls are contained in a larger expanded ball
that the algorithm already maintains. As a result, the algorithm retains summaries at only a logarithmic
number of scales, with no restriction on the spread.

Finally, whenever a miss updates the collection of summaries, the algorithm uses deterministic convex optimization to compute a single ball enclosing the expanded summary balls. The summaries contain enough information to guarantee that this ball provides the desired approximation for the original point set, so the algorithm maintains its answer online without storing all points that arrived in the stream.

\paragraph*{Recovering a support after expiration.}

In a sliding window, points can expire, so an old minimum
enclosing ball may no longer be useful: some of the points
that determine it may have left the window. To address this,
we maintain several scans that start at different times.
Each scan stores an initial minimum enclosing ball and
processes every point that arrives after its starting time.
When answering a query, we select a scan whose initial
support is still inside the current window. Its initial
ball accounts for the earlier points that the scan did not
process individually, while the scan itself accounts for
all later arrivals.

The main challenge is to find a scan whose initial ball
also provides a good summary of the earlier points that
are still in the window. We solve this by dividing the
stream into consecutive groups, arranged in a hierarchy
of decreasing enclosing radii. For each group, we look
for a small collection of points, called a witness, whose
minimum enclosing ball has a sufficiently large radius.
If the witness is still entirely inside the current
window, the center-motion inequality guarantees that its
minimum enclosing ball is close to the ball of the larger
group. We can therefore use the witness to account for
the earlier surviving points in that group.

If expiration removes part of the witness, we move to the first
smaller group that still intersects the window and repeat the same
procedure. Since the groups are consecutive, this search
does not skip any points that remain in the window.
Eventually, we find a valid initial support, and the
selected scan has already processed every arrival after
that support.

The selected scan needs an additional radius allowance only for its initial ball, because this ball is used to represent the earlier points that the scan did not process individually. We must choose the radius decrease between consecutive levels of the hierarchy so that this allowance is small enough to preserve the desired approximation.

A uniform decrease across all levels would require too many levels, so we use the variational inequality from our geometric analysis to adapt the decrease to the radius of the initial ball. The inequality shows that the amount of allowance needed varies with this radius, especially near the critical breakpoint of the minimizing survival function. By choosing the radius decrease accordingly, we can reduce the number of levels while maintaining the approximation guarantee. This gives a hierarchy of depth proportional to the reciprocal of the desired accuracy, which leads to the exponent in our sliding-window space bound.

Finally, as the scale of the input changes, the algorithm
creates new radius guesses when needed. A cache of two
previously seen points, together with the first point of the stream, provides the initial information
required to start each new guess.

\paragraph*{A streaming lower bound from the geometric construction.}

The geometric construction shows that some families of balls require an enclosing radius close to \(\kappa\). However, this alone does not prove a streaming lower bound: an algorithm might store information about the input in a way that avoids storing the balls themselves. To rule this out, we use the contact points of the geometric construction to build two types of streams that are difficult for a small-memory algorithm to distinguish.

We organize the construction as a branching tree. Each edge is assigned its own orthogonal direction, and each path through the tree defines one of the nearly extremal point configurations. The stream is built in stages. At each stage, a row of bits determines which contact points are inserted for the possible next branches. The stream reveals which branch is relevant only at a later stage.

This gives two different cases. If, at every stage, the bit corresponding to the relevant branch is absent, then all points in the stream fit inside a unit ball. In contrast, if that bit is present at every stage, the stream contains all the contact points of one nearly extremal configuration. Its minimum enclosing ball therefore has radius close to \(\kappa\). Thus, the two cases have noticeably different optimal radii.

We next show that a small-memory algorithm cannot reliably distinguish these cases. Intuitively, a state containing only a few bits cannot reveal much information about a randomly chosen bit in an independent row of bits. We apply this observation at each stage using a hybrid argument. The argument allows the algorithm's state to be any randomized encoding of the stream, rather than assuming that it stores particular points or summaries.

Finally, the construction initially uses many orthogonal directions, and hence may require high dimension. We replace these directions with almost orthogonal sign vectors. Since each difference between two constructed points involves only a bounded number of directions, this replacement preserves the gap between the two optimal radii using only logarithmic dimension. We then round the coordinates consistently so that the points have rational coordinates, while preserving the radius gap and ensuring constant spread. Together, these steps give a lower bound for every small-memory one-pass algorithm, even if the algorithm outputs only an estimate of the radius.

\paragraph*{Maintaining the data structure under arbitrary deletions.}

In a fully dynamic setting, points can be both inserted and deleted. We store the current points and organize them into levels so that each update modifies only a small part of the structure rather than rebuilding it from scratch.

The main difficulty is that a single point may be deleted at any moment. Rather than relying on a few supporting points to represent the data, we summarize large groups of points: if only a small fraction of a group is deleted, the remaining points still provide a useful summary.

At each level, we first remove a small fraction of points that are far from the coordinatewise median. We then build a summary using the remaining points. The key property is that, even after the allowed deletions, the average squared distance of a sufficiently large group of remaining points from the center of a ball containing almost all the original points stays bounded. This lets us build a useful summary without knowing the future deletions.

To find the best summary efficiently, we optimize over the large subsets of points. The subset that gives the largest value consists of the points farthest from the current trial center. We can find these points using a linear-time selection algorithm, rather than checking every possible subset. The resulting summary defines a ball that contains most of the points at that level. Only a constant fraction of the points passes to the next level.

We also need to ensure that errors do not grow as we move through the levels. Each summary satisfies the same bound at the center of the current optimal ball. Therefore, taking a weighted average of these summaries preserves that bound. In addition, the summaries satisfy the pairwise center-motion inequality needed to apply our sharp enclosure theorem.

Finally, we arrange the updates so that rebuilding does not cause a large delay. Each new level is prepared gradually, using an earlier snapshot of the data. We start building it early enough that it is ready before the next level needs it. This ensures that every query uses summaries built from compatible snapshots. Since the number of levels is logarithmic and each level takes bounded time per update, the algorithm achieves our worst-case update-time bound, including the final computation of the enclosing ball.

\subsection{Preliminaries}\label{s:prelim}
\paragraph*{Computational model.}

We use the real-RAM model, in which each arithmetic operation, including square roots, takes constant time. Each coordinate uses one memory word, so a point in \(\mathbb R^d\) uses \(d\) words. Our space bounds count all memory used by the algorithm, including the memory needed to answer queries.

We treat repeated points as separate items. In a stream, each occurrence is identified by its timestamp. In the fully dynamic setting, each point has a unique identifier, so that it can be identified and deleted separately.

\paragraph*{Geometric and streaming notation.}

For a finite multiset \(P\subseteq\mathbb R^d\), let
\(\meb(P)=B(c,\rad(P))\)
denote the smallest ball containing all points in \(P\), where \(c\) is its center and \(\rad(P)=\inf\{s\ge 0:\exists v\in\mathbb R^d\text{ with }\|x-v\|\le s\text{ for all }x\in P\}\) is its radius. For the empty set, we define \(\rad(P)=0\) and allow any center. If \(B=B(c,s)\) is a ball and \(a\ge 0\), then \(aB\) denotes the ball with the same center and radius \(as\).

We define the \emph{spread} \(\alpha\) of a stream prefix as the ratio between its largest and smallest positive pairwise distances, and write \(H=1+\log\alpha\), where \(\log\) is the natural logarithm.

For a stream of \(m\) occurrences and a window length \(N\ge 1\), the \emph{current window} consists of the \(N\) most recent occurrences, or all \(m\) occurrences if fewer than \(N\) have arrived. For a finite multiset \(P\subseteq\mathbb R^d\) and a factor \(\gamma\ge 1\), a \emph{\(\gamma\)-approximate enclosing ball} is a ball \(B(v,U)\) satisfying \(\max_{x\in P}\|x-v\|\le U\le \gamma\rad(P)\), while a \emph{scalar \(\gamma\)-estimate} of its radius is a number \(R\) satisfying \(\rad(P)\le R\le \gamma\rad(P)\).

\paragraph*{Space accounting.}

Our lower bound measures memory in bits and applies to algorithms with arbitrary internal states. Our upper bounds, on the other hand, are stated in real-RAM words. In Sections~\ref{s:insert} and~\ref{s:fifo}, we show that, on the inputs used in our lower bound, the upper-bound algorithms can be implemented with only polylogarithmically many bits. The real-RAM upper bounds themselves allow the input coordinates to be arbitrary real numbers.

\section{The sharp enclosure inequality}\label{sec:packing}
Our algorithms represent parts of the input using small balls. Each ball gives information about the minimum enclosing ball of the points seen so far. However, these balls are not necessarily nested: a ball for an earlier set of points need not be contained in the ball for a later set, even when the point sets are nested. 
This raises a basic question: 
\emph{how large must a single ball be to contain all these smaller balls?} 
 We show that the stability inequality for minimum enclosing balls gives the exact answer.

We first establish a stability property of minimum enclosing balls together with an exact algorithm for small point sets.

\begin{lemma}[Stability of the minimum enclosing ball]
\label{l:minball}
Let \(B(c,s)\), with \(s\geq 0\), be the minimum enclosing
ball of a nonempty multiset of \(n\) points in
\(\mathbb R^d\).
Then \(c\) belongs to the convex hull of at most \(d+1\)
affinely independent boundary points (input points
\(x\) satisfying \(\|x-c\|=s\)). 
Moreover, for every ball \(B(v,t)\) containing the
multiset, \(s^2+\|c-v\|^2\leq t^2\).

Given the input coordinates, a uniform real-RAM algorithm
computes the exact center and radius of the minimum
enclosing ball in
\(O(2^n(d+n)^4)\) elementary operations and
\(O(dn)\) auxiliary space.
\end{lemma}

\begin{proof}
Let \(P\) be the convex hull of the boundary points of
the minimum enclosing ball. We first show that \(c\in P\).
Suppose otherwise, and let \(p\) be the projection of
\(c\) onto \(P\). By the characterization of Euclidean
projections, every boundary point \(x\in P\) satisfies
\(\langle c-p,x-p\rangle\leq 0\), and consequently
\(\langle c-p,x-c\rangle\leq -\|c-p\|^2<0\).

Consider moving the center from \(c\) toward \(p\),
replacing it with \(c_\lambda=c+\lambda(p-c)\).
For every boundary point \(x\),
\[
\begin{aligned}
\|x-c_\lambda\|^2
=\|x-c+\lambda(c-p)\|^2
&=\|x-c\|^2
 +2\lambda\langle x-c,c-p\rangle
 +\lambda^2\|c-p\|^2\\
&\leq s^2-(2\lambda-\lambda^2)
       \|c-p\|^2<s^2
\end{aligned}
\]
for sufficiently small \(\lambda>0\).
All nonboundary input points have strictly positive
slack, and there are finitely many of them.
Thus, for sufficiently small \(\lambda>0\),
the ball centered at \(c_\lambda\) with radius
\(\max_x\|x-c_\lambda\|\) has radius strictly
smaller than \(s\), contradicting the minimality
of \(B(c,s)\). Hence \(c\in P\).

We choose a convex representation of \(c\) using a
minimum number of positive coefficients. Its support
must be affinely independent: otherwise, an affine
dependence would allow us to perturb the coefficients
while preserving their sum and weighted mean until one
coefficient becomes zero, contradicting minimality of
the support. By Carath\'eodory's theorem, the support
has at most \(d+1\) points.

Let \(X\) be a random boundary point drawn according
to these convex coefficients. Then \(\mathbb E[X]=c\)
and \(\mathbb E[\|X-c\|^2]=s^2\). For any ball
\(B(v,t)\) containing the input points, expanding the
squared distance around \(c\) and using
\(\mathbb E[X-c]=0\) gives
\[
s^2+\|c-v\|^2=\mathbb E[\|X-v\|^2]\leq t^2,
\]
where the inequality uses that \(B(v,t)\) contains
every point in the support of \(X\).

We now describe the exact algorithm. We enumerate all
affinely independent subsets \(S\) of at most \(d+1\)
input points. For each subset, we compute the unique
circumcenter in its affine span by solving the
corresponding Gram system (taking the radius-zero ball
centered at the point when \(|S|=1\)). We test whether
the resulting ball contains all input points, and among
all feasible candidates we return one of minimum radius.
The convex-hull characterization proved above guarantees
that the minimum enclosing ball appears among these
candidates, so the algorithm is exact.

There are at most \(2^n\) subsets. Each Gram system
and containment test takes \(O((d+n)^4)\) elementary
operations, and testing candidates one by one uses
\(O(dn)\) auxiliary space.
\end{proof}

\subsection{Optimizing over the distribution of radii}

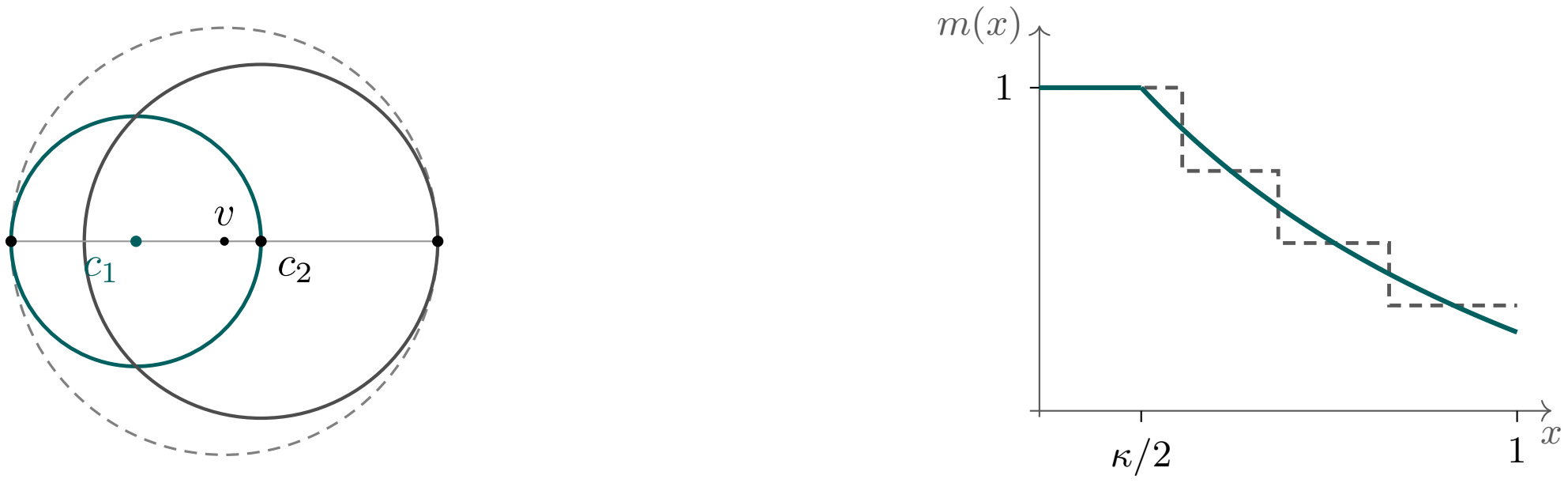
\begin{figure}[htbp]
\centering
\begin{minipage}[c]{.44\linewidth}\centering
\begin{tikzpicture}[x=1.48cm,y=1.48cm,font=\small]
\draw[black!50,densely dashed,line width=.6pt] (.5,0) circle (1.20710678);
\draw[teal!75!black,line width=.9pt] (0,0) circle (.70710678);
\draw[black!70,line width=.8pt] (.70710678,0) circle (1);
\draw[black!40] (-.70710678,0)--(1.70710678,0);
\fill[teal!75!black] (0,0) circle (.032) node[below left] {\(c_1\)};
\fill (.70710678,0) circle (.032) node[below right] {\(c_2\)};
\fill (.5,0) circle (.025) node[above] {\(v\)};
\fill (-.70710678,0) circle (.032);
\fill (1.70710678,0) circle (.032);
\end{tikzpicture}
\end{minipage}\hfill
\begin{minipage}[c]{.52\linewidth}\centering
\begin{tikzpicture}[x=8cm,y=5.2cm,font=\footnotesize]
\draw[->,black!65] (.49,.48)--(1.036,.48) node[below] {\(x\)};
\draw[->,black!65] (.5,.47)--(.5,1.10) node[left] {\(m(x)\)};
\draw (.5,1)--(.49,1) node[left] {\(1\)};
\draw (1,.48)--(1,.462) node[below] {\(1\)};
\draw (.60653,.48)--(.60653,.462) node[below] {\(\kappa/2\)};
\draw[black!65,densely dashed,line width=.9pt] (.5,1)--(.64951905,1)--(.64951905,.8660254)--(.75,.8660254)--(.75,.75)--(.8660254,.75)--(.8660254,.64951905)--(1,.64951905);
\draw[teal!75!black,line width=1.15pt,domain=.60653066:1,samples=60] plot (\x,{.60653066/\x});
\draw[teal!75!black,line width=1.15pt] (.5,1)--(.60653066,1);
\end{tikzpicture}
\end{minipage}
\caption{Left: two balls with radii \(1/\sqrt2\) and one, whose centers are separated by \(1/\sqrt2\). The dashed circle is their common minimum enclosure, centered at \(v\). Right: the survival function of a four-radius extremal family (dashed) and the limiting survival function at the sharp constant (solid). The full distribution, rather than any prescribed number of contact balls, determines the threshold.}\label{fig:extrema}
\end{figure}

Consider the minimum enclosing balls of a sequence of nested point sets. As the point sets grow, their minimum enclosing balls may move and are not necessarily contained in one another. However, Lemma~\ref{l:minball} shows that the squared distance between the centers of any two such balls is bounded by the difference between their squared radii.
Figure~\ref{fig:extrema} illustrates why this does not make the balls themselves nested.

The following theorem shows that this bound is enough to guarantee that all the balls fit inside a single larger ball. It also shows that the size of this larger ball cannot be improved.

\begin{theorem}[Sharp enclosure of a chain of balls]\label{t:geometry}
Let \(h\ge 1\) be an integer, and let
\(B_1,\ldots,B_h\) be closed balls in \(\mathbb R^d\), with centers
\(c_1,\ldots,c_h\) and nonnegative radii \(s_1,\ldots,s_h\).
Suppose that, for every pair \(i,j\), we have \(\|c_i-c_j\|^2\le |s_i^2-s_j^2|\).
Then there is a closed ball of radius \(\kappa\max_{1\le i\le h}s_i\), where
\(\kappa=2/\sqrt{\mathrm e}\),
that contains all the balls \(B_1,\ldots,B_h\).

Moreover, the constant \(\kappa\) is best possible. No smaller constant holds for all dimensions and all numbers of balls. This remains true even when the balls are minimum enclosing balls of nested finite point sets \(P_1\subseteq\cdots\subseteq P_h\subseteq\mathbb R^d\).
\end{theorem}

\begin{proof}
If all radii are zero, the assumed inequality implies that all centers are equal, so the result is immediate. Otherwise, we can scale all distances so that the largest radius is \(1\).

We now ask whether all the balls can fit inside a ball of radius \(\rho\ge 1\). We define
\(V_\rho=\min_{v\in\mathbb R^d}\max_{1\le i\le h}\bigl(\|v-c_i\|^2-(\rho-s_i)^2\bigr)\).

The expression inside the maximum measures how much the \(i\)-th ball fails to fit inside the proposed enclosing ball. Taking the maximum considers the worst-fitting ball, and minimizing over \(v\) finds the best possible center.
Therefore, all the balls fit inside a ball of radius \(\rho\) if and only if \(V_\rho\le 0\).

Let \([h]=\{1,\ldots,h\}\) be the set of indices, and let
\[
\Delta_h=\left\{w\in\mathbb R^h:
w_i\ge 0\text{ for all }i,\quad
\sum_{i=1}^h w_i=1\right\}
\]
be the set of probability vectors on \([h]\).

The key idea is to replace the search for an enclosing center with a search over probability distributions on the balls. This is useful because the resulting expression involves the pairwise distances between the ball centers, which we can bound using our assumed center-motion inequality.

More precisely, we have
\begin{equation}\label{eq:dual}
 V_\rho=\max_{w\in\Delta_h}\left\{
 \frac12\sum_{i,j=1}^h w_iw_j\|c_i-c_j\|^2
       -\sum_{i=1}^h w_i(\rho-s_i)^2\right\}.
\end{equation}
We prove this equality in two steps.

First, fix any probability vector \(w\in\Delta_h\). The weighted average of the expressions
\(\|v-c_i\|^2-(\rho-s_i)^2\) is minimized when \(v\) is the weighted average of the centers,
\(\bar c=\sum_{i=1}^h w_i c_i\).
By the weighted-variance identity \(\sum_{i=1}^h w_i\|c_i-\bar c\|^2=\frac12\sum_{i,j=1}^h w_iw_j\|c_i-c_j\|^2\), the minimum weighted average at \(\bar c\) is
\[
\frac12\sum_{i,j=1}^h w_iw_j\|c_i-c_j\|^2
-\sum_{i=1}^h w_i(\rho-s_i)^2.
\]
Since a weighted average cannot exceed the largest term, this proves that the right-hand side of~\eqref{eq:dual} is at most \(V_\rho\).

For the reverse inequality, let \(v^*\) be a center that minimizes the definition of \(V_\rho\). We call an index \(i\) \emph{tight} if
\(\|v^*-c_i\|^2-(\rho-s_i)^2=V_\rho\).
The center \(v^*\) must lie in the convex hull of the centers \(c_i\) corresponding to tight indices. Otherwise, moving \(v^*\) slightly toward this convex hull would decrease all tight expressions while keeping the other expressions below the maximum. This would contradict the optimality of \(v^*\).

Therefore, we can choose probability weights supported on the tight indices such that \(v^*=\sum_{i=1}^h w_i c_i\).
For these weights, the weighted average of the expressions at \(v^*\) equals their maximum, namely \(V_\rho\). By the same weighted-variance identity, this weighted average equals the right-hand side of~\eqref{eq:dual}. This proves the reverse inequality and establishes~\eqref{eq:dual}.

We now use the weights to view the radii of the balls as a probability distribution. Because the bound on the distance between two centers depends only on their radii, choosing two balls independently at random lets us express the average squared center distance in terms of the radius distribution alone.

Fix a weight vector \(w\in\Delta_h\). We use these weights to choose a ball at random: ball \(i\) is chosen with probability \(w_i\). Let \(X\) denote the radius of the chosen ball, and let \(X'\) be the radius of an independent second choice.
To describe the distribution of these radii, we define the survival function \(m(x)=\Pr[X\ge x]\) for \(0\le x\le 1\), which gives the probability that a randomly chosen ball has radius at least \(x\).

By the assumed center-motion bound, every pair of balls satisfies \(\|c_i-c_j\|^2\le |s_i^2-s_j^2|\).
Averaging this inequality over two independent draws \((i,j)\) with probability \(w_iw_j\) gives
\[
\frac12\sum_{i,j=1}^h w_iw_j\|c_i-c_j\|^2
\le
\frac12\sum_{i,j=1}^h w_iw_j|s_i^2-s_j^2|
=\frac12\mathbb E|X^2-X'^2|.
\]

We can rewrite the expectation using the identity \(|X^2-X'^2|=X^2+X'^2-2\min\{X^2,X'^2\}\).
Since \(X\) and \(X'\) have the same distribution, \(\mathbb E[X'^2]=\mathbb E[X^2]\). Thus,
\[
\frac12\mathbb E|X^2-X'^2|
=\mathbb E X^2-\mathbb E\min\{X^2,X'^2\}
=\mathbb E X^2-\int_0^1 2x\,m(x)^2\,dx,
\]
where the last equality follows from the independence of \(X\) and \(X'\) and the definition \(m(x)=\Pr[X\ge x]\) (so \(m(x)^2\) is the probability that both radii are at least \(x\)). We also use the standard identity \(\mathbb E X=\int_0^1 m(x)\,dx\).

To simplify the objective in~\eqref{eq:dual}, we define the \emph{deficit}
\begin{equation}\label{eq:deficit}
D_\rho(m)=\rho^2+
\int_0^1\bigl(2x\,m(x)^2-2\rho m(x)\bigr)\,dx,
\end{equation}
which depends only on the radius distribution rather than on the positions of individual balls.
Combining the upper bound on \(\frac12\sum_{i,j=1}^h w_iw_j\|c_i-c_j\|^2\) above with
\(\sum_{i=1}^h w_i(\rho-s_i)^2=\mathbb E(\rho-X)^2=\rho^2-2\rho\mathbb E X+\mathbb E X^2\),
the \(\mathbb E X^2\) terms cancel and we obtain
\[
\frac12\sum_{i,j=1}^h w_iw_j\|c_i-c_j\|^2
-\sum_{i=1}^h w_i(\rho-s_i)^2
\le
-\rho^2+\int_0^1
\bigl(2\rho m(x)-2x\,m(x)^2\bigr)\,dx
=-D_\rho(m).
\]
Therefore, rather than analyzing the individual balls and their centers directly, it suffices to lower-bound \(D_\rho(m)\) over all radius distributions.

We now lower-bound \(D_\rho(m)\) by minimizing the integrand separately for each \(x\).
Indeed, for a fixed \(x>0\), the expression \(2x\,m(x)^2-2\rho m(x)\)
is a quadratic function of \(m(x)\) whose unconstrained minimum occurs at \(m(x)=\rho/(2x)\). Since \(m(x)\) is a probability, it must lie in \([0,1]\), so its minimum over this interval is attained at
\(m_*(x)=\min\{1,\rho/(2x)\}\), with \(m_*(0)=1\).

Now assume \(\rho\in[1,2]\). This choice is also a valid survival function. It equals \(1\) for \(0\le x\le\rho/2\) and decreases as \(\rho/(2x)\) for \(\rho/2<x\le1\). In particular, it corresponds to a distribution with an atom of mass \(\rho/2\) at radius \(1\) and density \(\rho/(2x^2)\) on \((\rho/2,1)\). Therefore, the pointwise minimum is compatible with the requirement that \(m\) be a survival function.

Since \(m_*(x)\) minimizes the integrand at every \(x\), we have \(D_\rho(m)\ge D_\rho(m_*)\).
To evaluate \(D_\rho(m_*)\), we split the integral at \(x=\rho/2\), where the formula for \(m_*\) changes. Below this point, \(m_*(x)=1\), and the integrand is \(2x-2\rho\). Above this point, \(m_*(x)=\rho/(2x)\), and the integrand is \(-\rho^2/(2x)\). Hence,
\[
D_\rho(m_*)
=\rho^2+
\int_0^{\rho/2}(2x-2\rho)\,dx
-\int_{\rho/2}^1\frac{\rho^2}{2x}\,dx
=\rho^2\left(
\frac14-\frac12\ln\frac{2}{\rho}
\right).
\]

Finally, we set \(\rho=\kappa=2/\sqrt{\mathrm e}\). By this definition, \(\ln(2/\rho)=1/2\), so \(D_\rho(m_*)=0\). It follows that \(D_\rho(m)\ge0\) for every survival function \(m\). Therefore, every weighted objective in~\eqref{eq:dual} is nonpositive, which proves \(V_\rho\le0\) and hence that all the given balls fit inside a ball of radius \(\kappa\).

\paragraph*{Sharpness.}

We show that no constant smaller than \(\kappa=2/\sqrt{\mathrm e}\) can satisfy the enclosure theorem.
Indeed, fix any proposed radius \(\rho\in[1,\kappa)\). By the preceding calculation,
\(D_\rho(m_*)=\rho^2\bigl(\tfrac14-\tfrac12\ln(2/\rho)\bigr)<0\).
Thus, the distribution with survival function \(m_*\) has negative deficit. We use this distribution to construct a finite family of balls.

The distribution \(m_*\) may assign positive probability to infinitely many radii. To obtain a finite family, we approximate it by rounding the radii to a sufficiently fine finite grid in \([0,1]\), keeping the largest radius equal to one. As the grid becomes finer, the rounded radii approach the original radii, and the corresponding deficits approach \(D_\rho(m_*)\). Hence, for a sufficiently fine grid, the resulting finite distribution still has negative deficit.

We list the distinct radii with positive probability in increasing order: \(s_1<s_2<\cdots<s_h=1\),
where \(h\) is the number of distinct radii in the finite distribution, and let \(w_i>0\) be the probability assigned to radius \(s_i\) (so \(\sum_{i=1}^h w_i=1\)).

We next choose centers so that every pair satisfies the center-distance bound with equality. Starting from an arbitrary center \(c_1\), we obtain each subsequent center \(c_{i+1}\) by adding a displacement in a direction perpendicular to all previous displacements, with length \(\sqrt{s_{i+1}^2-s_i^2}\).
Such directions can be chosen in a sufficiently high-dimensional Euclidean space.

Since the displacements are mutually orthogonal, the squared distance between two centers is the sum of the squared lengths of the intervening displacements. In particular, for \(i<j\), we have \(\|c_i-c_j\|^2=\sum_{\ell=i}^{j-1}(s_{\ell+1}^2-s_\ell^2)=s_j^2-s_i^2\).
Therefore, \(\|c_i-c_j\|^2=|s_i^2-s_j^2|\) for every pair of centers.

Consider the balls \(B(c_i,s_i)\) with weights \(w_i\). Because all the pairwise distance bounds hold with equality, the corresponding dual objective is exactly the negative of the deficit of the finite radius distribution. This deficit is negative, so the objective is positive:
\[
\frac12\sum_{i,j=1}^h w_iw_j\|c_i-c_j\|^2
-\sum_{i=1}^h w_i(\rho-s_i)^2>0.
\]
By the dual identity~\eqref{eq:dual}, this implies \(V_\rho>0\). Thus, no ball of radius \(\rho\) can contain all the constructed balls.

It remains to show that these balls can arise as minimum enclosing balls of nested point sets. We choose a unit vector \(u\) perpendicular to all the center displacements, and for each \(i\) we define the two points \(p_i^+=c_i+s_i u\) and \(p_i^-=c_i-s_i u\).
Let \(P_i=\{p_j^+,p_j^-:1\le j\le i\}\) be the set of all points inserted up to stage \(i\).
By construction, these point sets are nested.

We claim that the minimum enclosing ball of \(P_i\) is \(B(c_i,s_i)\). Indeed, consider a point from an earlier pair, with \(j<i\). Since \(u\) is perpendicular to all the center displacements, we have
\(\|p_j^\pm-c_i\|^2=\|c_j-c_i\|^2+s_j^2=(s_i^2-s_j^2)+s_j^2=s_i^2\).
Thus, every earlier point lies on the boundary of \(B(c_i,s_i)\). The two new points also lie on its boundary, so this ball contains \(P_i\).

On the other hand, the two new points are at distance \(2s_i\) from each other. Any ball containing both must have radius at least \(s_i\). Therefore, no smaller ball can contain \(P_i\), and we conclude that \(\meb(P_i)=B(c_i,s_i)\).
We have therefore constructed nested point sets whose minimum enclosing balls cannot all fit inside a ball of radius \(\rho\). Since this construction applies for every \(\rho\in[1,\kappa)\), and a single unit ball rules out every \(\rho<1\), no constant smaller than \(\kappa\) can satisfy the enclosure theorem. Hence, the constant \(\kappa=2/\sqrt{\mathrm e}\) is sharp.
\end{proof}

The next two subsections develop tools used by our algorithms to maintain and compute approximate minimum enclosing balls. 
The first subsection (Section~\ref{s:robust}) shows that the sharp enclosure bound remains valid, up to a small additional error, when the center-distance inequalities hold only approximately. This is important because the algorithms maintain approximate information about the balls rather than exact inequalities. We also give a deterministic procedure for computing a nearly optimal ball that contains a given collection of balls. Together, these results allow us to turn the approximate information maintained by the algorithms into an explicit enclosing ball.

The second subsection (Section~\ref{s:quadratics}) introduces a way to summarize point sets using quadratic functions instead of storing the points themselves. Each such function is described by a center and a nonnegative scalar, and represents the average squared distance from a point to the set. The key property is that convex combinations of these functions have the same form. We use this property to construct a small number of summaries whose maximum approximates the maximum of an entire family of functions. This provides a compact way to combine information from different parts of the data structure while controlling the approximation error.

\subsection{Approximate containment and computation}\label{s:robust}

Theorem~\ref{t:geometry} shows that balls satisfying the center-motion inequality can be enclosed in one ball of radius \(\kappa S\), where \(S\) is the largest radius. In our algorithms, this inequality may hold only approximately. The next lemma shows that we can still obtain a similar enclosure: we enlarge each ball by a factor of \(1+\delta\), and all the enlarged balls fit inside one ball whose radius is only slightly larger than \(\kappa S\).

\begin{lemma}[Perturbed chains]\label{l:perturbed}
For an integer \(h\ge1\) and \(\delta\in[0,1]\), let \(B_1,\ldots,B_h\) be closed balls in \(\mathbb R^d\), with centers \(c_i\) and nonnegative radii \(s_i\). Let \(S=\max_i s_i\). Suppose that, for every pair \(1\le i<j\le h\),
\begin{equation}\label{eq:approxchain}
s_i^2+\|c_i-c_j\|^2\le(1+\delta)^2s_j^2.
\end{equation}
Then there exists a ball that contains all the enlarged balls $B(c_i,(1+\delta)s_i)$ for $i=1,\ldots,h,$ 
and whose radius is at most
\[
\left(\kappa+\delta+
\frac{2\delta+\delta^2}{4(\kappa-1)}\right)S.
\]
In particular, when \(\delta=0\), this is exactly the bound \(\kappa S\) from Theorem~\ref{t:geometry}.
\end{lemma}

\begin{proof}
If $S=0$, then all radii are zero. The assumed inequality implies that all centers are equal, so the result is immediate. We may therefore assume $S>0$. Dividing all centers and radii by $S$, we may also assume that $S=1$. In particular, $0\le s_i\le1$ for every $i$.

Set
$b=(1+\delta)^2-1=2\delta+\delta^2$.
We first show that the approximate pairwise condition implies
$\|c_i-c_j\|^2\le |s_i^2-s_j^2|+b$
for all $i,j$. Indeed, if $i<j$, then \eqref{eq:approxchain} gives
\[
\begin{aligned}
\|c_i-c_j\|^2
\le (1+\delta)^2s_j^2-s_i^2
=s_j^2-s_i^2+bs_j^2
\le s_j^2-s_i^2+b.
\end{aligned}
\]
Since $s_j\ge s_i$ is not required, the last expression is at most
$|s_j^2-s_i^2|+b$ only when $s_j\ge s_i$. For the reverse ordering, the same bound follows by applying the assumed inequality to the pair in increasing index order and using the fact that its later radius is at most one. Thus the stated bound holds for every pair.

We now use the dual formula~\eqref{eq:dual}. For any weights $w\in\Delta_h$, the part of the dual objective involving the center distances satisfies
\[
\begin{aligned}
\frac12\sum_{i,j=1}^h w_iw_j\|c_i-c_j\|^2
\le
\frac12\sum_{i,j=1}^h w_iw_j|s_i^2-s_j^2|
+\frac b2\sum_{i,j=1}^h w_iw_j
=
\frac12\sum_{i,j=1}^h w_iw_j|s_i^2-s_j^2|
+\frac b2.
\end{aligned}
\]
Here we used $\sum_iw_i=1$, which implies
$\sum_{i,j}w_iw_j=1$. Therefore, compared with the exact center-motion inequality, the dual objective can increase by at most $b/2$.

The proof of Theorem~\ref{t:geometry} shows that, under the exact center-motion inequality, the dual objective is nonpositive when the candidate enclosing radius is $\kappa$. Consequently, for our approximately satisfying balls, the dual objective at radius $\kappa$ is at most $b/2$, for every $w\in\Delta_h$.

We next show that increasing the candidate radius removes this error. Let
$\rho=\kappa+a$, where $a\ge0$. For each ball, the corresponding squared term in the dual objective changes by
\[
\begin{aligned}
(\kappa+a-s_i)^2-(\kappa-s_i)^2
=2(\kappa-s_i)a+a^2 
\ge 2(\kappa-1)a,
\end{aligned}
\]
where the inequality follows from $s_i\le1$. Thus, for any weights $w\in\Delta_h$,
\[
\sum_iw_i(\kappa+a-s_i)^2
\ge
\sum_iw_i(\kappa-s_i)^2+2(\kappa-1)a.
\]
Since this term is subtracted in the dual objective, increasing the radius from $\kappa$ to $\kappa+a$ decreases that objective by at least $2(\kappa-1)a$.

Choose
$a=b/(4(\kappa-1))$.
Then
$2(\kappa-1)a=b/2$,
which exactly cancels the maximum additive error found above. Hence the dual objective at radius $\kappa+a$ is nonpositive for every $w\in\Delta_h$. By the dual identity~\eqref{eq:dual}, this means that
$V_{\kappa+a}\le0$.
By the definition of $V_\rho$, there is therefore a ball of radius $\kappa+a$ containing all the original balls $B_i$.

Finally, enlarge this enclosing ball by an additional $\delta$. Since $s_i\le1$, every expanded ball $B(c_i,(1+\delta)s_i)$ is contained in the ball with the same center as $B_i$ and radius $s_i+\delta$. Thus, enlarging the common enclosing ball by $\delta$ is enough to contain all the expanded balls. The resulting radius is 
$\kappa+a+\delta
=
\kappa+\delta+
\frac{2\delta+\delta^2}{4(\kappa-1)}.
$ 
Rescaling by $S$ gives the claimed bound.
\end{proof}

After finding that a common enclosing ball of nearly optimal radius exists, we also need an efficient way to compute one. The following lemma gives a deterministic algorithm for this task. The idea is to start with one of the input centers and repeatedly move toward a ball that is currently farthest from the candidate center. By choosing the step size appropriately and keeping the best candidate found, we obtain an enclosing ball whose radius is arbitrarily close to optimal. The algorithm uses only $O(d)$ additional space, so it is also suitable for settings where the input balls cannot all be stored in working memory.

\begin{lemma}[Computing an enclosure]\label{l:decode}
Let $B(c_i,b_i)$, for $1\le i\le m$, be closed balls in $\mathbb R^d$, with centers $c_i$ and nonnegative radii $b_i$. Suppose that we are given $R>0$ such that
$\max_{1\le i,k\le m}\|c_i-c_k\|\le 2R$.
For any $\eta\in(0,1]$, there is a deterministic algorithm that computes a ball containing all the input balls and whose radius is at most $\eta R$ larger than the minimum possible radius. The algorithm uses $O(dm/\eta^2)$ arithmetic operations and $O(d)$ additional space beyond the read-only input.
\end{lemma}

\begin{proof}
We first express the problem as an optimization over the center of the enclosing ball. If we choose a center $v\in\mathbb R^d$, then the smallest ball centered at $v$ that contains all the input balls has radius
$F(v)=\max_{1\le i\le m}\bigl(\|v-c_i\|+b_i\bigr)$.
Thus, we want to find a point $v$ that minimizes $F(v)$. Let $v_*$ be an optimal point.

We may assume that $v_*$ belongs to the convex hull of the input centers. Indeed, if it lies outside this convex hull, projecting it onto the convex hull does not increase its distance to any input center. Therefore, the value of $F$ cannot increase under this projection.

We now describe how to approximate $v_*$. Start with $v_1=c_1$, and set
$q=\left\lceil\frac{4}{\eta^2}\right\rceil,
\qquad
a=\frac{2R}{\sqrt q}$.
We perform $q$ iterations. At each iteration, we find an input ball that is farthest from the current center, taking its radius into account. More precisely, at the current point $v_j$, choose an index $i$ for which
$F(v_j)=\|v_j-c_i\|+b_i$.
If $v_j\ne c_i$, let
$g_j=\frac{v_j-c_i}{\|v_j-c_i\|}$;
otherwise, set $g_j=0$. We then move the current point toward the selected center:
$v_{j+1}=v_j-a g_j$.
Throughout the algorithm, we keep the point among $v_1,\ldots,v_q$ with the smallest value of $F$.

We next show that one of these points gives the required approximation. The function $F$ is convex, and $g_j$ is a subgradient of $F$ at $v_j$. Also, $\|g_j\|\le1$. By the subgradient inequality,
$F(v_j)-F(v_*)\le\langle g_j,v_j-v_*\rangle$.
Using the update rule and expanding the squared distance to the optimal point, we obtain
\[
\begin{aligned}
\|v_{j+1}-v_*\|^2
&=\|v_j-v_*-ag_j\|^2 
=\|v_j-v_*\|^2
 -2a\langle g_j,v_j-v_*\rangle
 +a^2\|g_j\|^2\\
&\le \|v_j-v_*\|^2
 -2a\bigl(F(v_j)-F(v_*)\bigr)+a^2.
\end{aligned}
\]
Rearranging gives
$2a\bigl(F(v_j)-F(v_*)\bigr)
\le
\|v_j-v_*\|^2-\|v_{j+1}-v_*\|^2+a^2$.

We can now sum this inequality over all $q$ iterations. The squared-distance terms cancel except for the first and last terms, giving
$2a\sum_{j=1}^q\bigl(F(v_j)-F(v_*)\bigr)
\le
\|v_1-v_*\|^2+qa^2$.
Because $v_1=c_1$ and $v_*$ belongs to the convex hull of the input centers, the assumption on the pairwise distances gives $\|v_1-v_*\|\le2R$. Hence
\[
\frac1q\sum_{j=1}^q\bigl(F(v_j)-F(v_*)\bigr)
\le
\frac{4R^2+qa^2}{2aq}
=\frac{2R}{\sqrt q}
\le\eta R.
\]
At least one of the $q$ points must have a value no larger than this average. Since the algorithm keeps the point with the smallest value of $F$, its final value is at most $F(v_*)+\eta R$.

Finally, we output the ball centered at this point with radius equal to its value of $F$. By the definition of $F$, this ball contains every input ball. Each iteration requires scanning the $m$ input balls and computing distances in $\mathbb R^d$, which takes $O(dm)$ arithmetic operations. There are $q=O(1/\eta^2)$ iterations, so the total running time is $O(dm/\eta^2)$. The algorithm only needs to store the current point, the best point found, and a constant number of additional vectors in $\mathbb R^d$. Thus, it uses $O(d)$ additional space.
\end{proof}

\subsection{Convex combinations of squared distances}\label{s:quadratics}

Our insertion-only and fully dynamic algorithms often need to summarize a collection of points without storing all of them. We do this by keeping track of their average squared distances.

To see why this is possible, consider a nonempty point set $D\subseteq\mathbb R^d$. Let $a$ be the mean of its points, and let $b$ be the average squared distance of the points from $a$. Then, for every $v\in\mathbb R^d$,
$\frac{1}{|D|}\sum_{x\in D}\|v-x\|^2=\|v-a\|^2+b$.
Thus, instead of storing all the points in $D$, we only need to store the mean $a$ and the scalar $b$. These two quantities are enough to recover the average squared distance from any point $v$ to the points in $D$.

This representation has another useful property: it is preserved when we take convex combinations. More generally, consider quadratic functions of the form $f(v)=\|v-a\|^2+b$, where $b\ge0$. Any convex combination of such functions can again be written in the same form, with a new center and a nonnegative scalar. Therefore, we can combine summaries of different point sets without changing the type of representation.

The next lemma shows that this property can be used to summarize an entire family of quadratic functions by a single one. Given access to the function in the family that has the largest value at any queried point, we can construct a convex combination $g$ of the functions such that its value at its own center is close to the largest value of any function in the family at that center. The lemma also guarantees that this can be done with only $O(\delta^{-2})$ queries.

\begin{lemma}[Approximating a maximum of quadratic functions]\label{l:quadratics}
Let $\mathcal F$ be a finite family of functions on $\mathbb R^d$, each of the form
$f(v)=\|v-a\|^2+b$, where $b\ge0$.
Suppose that we can query an oracle which, for any point $v\in\mathbb R^d$, returns a function in $\mathcal F$ whose value at $v$ is maximum among all functions in $\mathcal F$.

For any $\delta\in(0,1]$ and any initial function $f_0\in\mathcal F$, Algorithm~\ref{alg:quadratic} terminates after $O(\delta^{-2})$ oracle calls and returns a convex combination $g$ of functions in $\mathcal F$ with the following properties:
$g(v)=\|v-c\|^2+s^2$ for every $v\in\mathbb R^d$,
for some center $c\in\mathbb R^d$ and some $s\ge0$, and
$\max_{f\in\mathcal F}f(c)\le(1+\delta)s^2$.

In other words, the value of every function in the family at the center $c$ is at most a factor $1+\delta$ larger than the minimum value $s^2$ of the combined function $g$.

Apart from the oracle calls, each iteration uses $O(d)$ arithmetic operations and $O(d)$ additional space.
\end{lemma}

The algorithm below  maintains a convex combination $g$ of the functions in $\mathcal F$. We write it as $g(v)=\|v-c\|^2+s^2$, where $c$ is its center and $s^2$ is its minimum value. At each iteration, we query the oracle at $c$ to find the function with the largest value there. If this value is at most $(1+\delta)s^2$, the desired guarantee holds and we stop. Otherwise, we add the returned function to the convex combination. The update moves the center toward the center of that function while adjusting the minimum value accordingly.

\begin{algorithm}[htbp]
\caption{Convex combination approximating the maximum of quadratic functions}\label{alg:quadratic}
\algio{A finite family \(\mathcal F\) of quadratics \(h(v)=\|v-a\|^2+b\) on \(\mathbb R^d\) with \(b\ge0\), a maximization oracle returning a member attaining \(F(v)=\max_{h\in\mathcal F}h(v)\) at any \(v\in\mathbb R^d\), an initial member \(f_0\in\mathcal F\), and \(\delta\in(0,1]\).}{A convex combination \(g\) of \(\mathcal F\) satisfying Lemma~\ref{l:quadratics}.}
\begin{steps}
\item Let \(c_0\) be the center of \(f_0\). Query the oracle at \(c_0\) and let \(f_1\) be the returned function.
\item If \(f_1(c_0)=0\), return \(f_0\). Otherwise initialize \(g\) to \(\tfrac12(f_0+f_1)\) using the mixture formula in Step~6 with \(\lambda=1/2\).
\item Set \(\lambda=\delta/(2(1+\delta))\).
\item Let \(c\) and \(s^2\) be the current center and minimum of \(g\). Query the oracle at \(c\), obtaining \(f\) with center \(a\) and minimum \(b\).
\item If \(f(c)\le(1+\delta)s^2\), return \(g\).
\item Replace \(g\) by \((1-\lambda)g+\lambda f\), with center \((1-\lambda)c+\lambda a\) and minimum \((1-\lambda)s^2+\lambda b+\lambda(1-\lambda)\|a-c\|^2\), and repeat from Step~4.
\end{steps}
\end{algorithm}

\begin{proof}[Proof of Lemma~\ref{l:quadratics}]
Let $F(v)=\max_{h\in\mathcal F}h(v)$. We first note that every convex combination of functions in $\mathcal F$ has the form $g(v)=\|v-c\|^2+s^2$. This follows from the weighted-variance identity, and the update in Step~6 gives the corresponding formulas for the new center and minimum.

We prove the iteration bound in two parts.

\textbf{Initialization.}
Let $f_0$ and $f_1$ have centers $c_0$ and $c_1$, and minimum values $b_0$ and $b_1$, respectively. Since $f_1$ is returned by the oracle at $c_0$, we have $F(c_0)=f_1(c_0)=b_1+\|c_0-c_1\|^2$.

If $F(c_0)=0$, then every function in $\mathcal F$ is nonnegative and has value at most zero at $c_0$. Thus every function vanishes at $c_0$, and returning $f_0$ satisfies the lemma.

Otherwise, the algorithm initializes $g=\tfrac12(f_0+f_1)$. By the weighted-variance identity, its minimum value is
\[
s^2=\frac{b_0+b_1}{2}+\frac{\|c_0-c_1\|^2}{4}
\ge \frac{b_1+\|c_0-c_1\|^2}{4}
=\frac{F(c_0)}{4},
\]
where we used $b_0,b_1\ge0$.

On the other hand, every convex combination $g$ of functions in $\mathcal F$ satisfies $g(v)\le F(v)$ for every $v$. In particular,
$s^2=\min_v g(v)\le \min_v F(v)\le F(c_0)$.
Therefore, throughout the algorithm, the minimum value of the maintained convex combination is at most $F(c_0)$, while its initial value is at least $F(c_0)/4$. In other words, this minimum can increase by a factor of at most four over the entire run.

\textbf{Progress in each iteration.}
Consider an iteration that does not terminate. Let $f$ be the function returned by the oracle at the current center $c$, and write $f(v)=\|v-a\|^2+b$, where $b\ge0$. Since the oracle returns a maximizer,
$F(c)=f(c)=b+\|a-c\|^2$.
The stopping condition fails, so $F(c)>(1+\delta)s^2$. With $\lambda=\delta/(2(1+\delta))$, this implies
$F(c)-s^2>2\lambda F(c)$.
Also, since $b\ge0$ and $g(c)=s^2$, we have
$\|a-c\|^2\le F(c)$ and $s^2\le F(c)$.

Let $s'^2$ be the minimum value after the update. By the update formula in Step~6,
\[
\begin{aligned}
s'^2
&=(1-\lambda)s^2+\lambda b
  +\lambda(1-\lambda)\|a-c\|^2
=s^2+\lambda(F(c)-s^2)
  -\lambda^2\|a-c\|^2\\
&\ge s^2+\lambda(F(c)-s^2)-\lambda^2F(c)
\ge s^2+\lambda^2F(c)
\ge (1+\lambda^2)s^2.
\end{aligned}
\]
Thus, every iteration that does not terminate increases the minimum value of the maintained convex combination by a factor of at least $1+\lambda^2$.

\textbf{Number of iterations.}
The minimum starts at least at $F(c_0)/4$ and never exceeds $F(c_0)$. Since each nonterminating iteration multiplies it by at least $1+\lambda^2$, the number of such iterations is at most
$\frac{\ln 4}{\ln(1+\lambda^2)}=O(\lambda^{-2})=O(\delta^{-2})$,
where the last equality follows from $\lambda=\delta/(2(1+\delta))$ and $\delta\in(0,1]$.

Finally, each iteration requires one oracle call and $O(d)$ additional arithmetic operations to update the center and minimum. Only a center in $\mathbb R^d$ and a constant number of scalars need to be stored, so the additional space is $O(d)$. This proves the lemma.
\end{proof}

\section{Insertion-only streams}\label{s:insert}
An insertion can move the optimum, but every lower bound obtained from earlier points remains valid. We represent each lower bound by a convex combination of squared-distance functions; a short list of these functions supplies covering balls satisfying the approximate center-motion inequality of Lemma~\ref{l:perturbed}.

\begin{theorem}\label{t:insert}
For every \(\e\in(0,1]\), there is a deterministic one-pass algorithm that maintains a \((\kappa+\e)\)-approximate enclosing ball for any finite stream of points in \(\mathbb R^d\) using \(O(d\e^{-2}\log(1/\e))\) space and \(O(d\e^{-6}\log(1/\e))\) worst-case update time, with no restriction on the spread.
\end{theorem}

\subsection{The maintained functions and the update rule}
We keep the first point \(p\) throughout the stream together with a creation-ordered list of quadratic functions \(g_i\), where each \(g_i\) has center \(c_i\), minimum \(s_i^2\), and associated ball \(B_i=B(c_i,s_i)\). We set
\[
 \tau=\e/32,\qquad\theta=\tau^2/32,
\]
where \(\tau\) controls the covering and enclosure error and \(\theta\) is the tighter tolerance needed for geometric radius growth. A point is covered if it lies in \((1+\tau)B_i\) for some stored \(B_i\); a missed point triggers one call to Algorithm~\ref{alg:quadratic}.

\begin{algorithm}[htbp]
\caption{Insertion-only maintenance of an enclosing ball}\label{alg:insertion}
\algio{An arriving point \(x\), the stored first point \(p\), and the creation-ordered list of quadratic functions.}{The updated list and an enclosing ball.}
\begin{steps}
\item On the first arrival, store \(x\) as \(p\), initialize the list with the singleton function \(v\mapsto\|v-p\|^2\), and return \(B(p,0)\).
\item If \(\|x-c_i\|\le(1+\tau)s_i\) for some stored ball \(B_i\), leave the list unchanged and return the current enclosing ball.
\item Run Algorithm~\ref{alg:quadratic} with tolerance \(\theta\) on the stored functions together with the singletons centered at \(p\) and \(x\), starting from the singleton at \(p\). Append the returned function \(g_j\) with center \(c_j\) and minimum \(s_j^2\).
\item Discard every earlier function \(g_i\) with \(s_i<\tau s_j/8\) (retaining \(p\)).
\item Let \(S=\max_i s_i\). If \(S=0\), return \(B(p,0)\); otherwise apply Lemma~\ref{l:decode} to the expanded balls \((1+\tau)B_i\) with scale \(S\) and accuracy \(\tau\), and return the resulting enclosing ball.
\end{steps}
\end{algorithm}

Each oracle call in Step~3 scans the stored list and the two singleton functions, maintaining its running convex combination as a center and a scalar. Step~5 reads the list without modifying it.

\subsection{Correctness and space}
\begin{proof}[Proof of Theorem~\ref{t:insert}]
Let \(P\) denote the multiset of points seen so far. We establish three invariants: the stored functions remain valid lower bounds, the expanded balls cover \(P\), and successive radii grow geometrically.

\paragraph*{Lower bounds and center motion.}
Every stored function \(g_i\) is a convex combination of squared-distance functions of input points in \(P\); this holds initially and is preserved by Step~3. Consequently, for any ball \(B(z,R)\) containing \(P\),
\[
 s_i^2=g_i(c_i)\le g_i(z)\le R^2,
\]
since \(s_i^2\) minimizes \(g_i\) and \(g_i(z)\) averages squared distances from \(z\) to points in \(B(z,R)\). In particular, every stored radius satisfies \(s_i\le\rad(P)\).

When \(g_j\) is created in Step~3, Lemma~\ref{l:quadratics} guarantees that the two singletons satisfy
\[
 \max\{\|p-c_j\|,\|x-c_j\|\}\le\sqrt{1+\theta}\,s_j,
\]
and every earlier stored function \(g_i\) satisfies
\[
 s_i^2+\|c_i-c_j\|^2=g_i(c_j)\le(1+\theta)s_j^2.
\]
Any two surviving functions were present together when the later one was created. Because \(\theta=\tau^2/32<\tau\), we have \(1+\theta\le(1+\tau)^2\), so the surviving list satisfies~\eqref{eq:approxchain} with parameter \(\tau\).

\paragraph*{Coverage after discarding a ball.}
Every arrival is either already covered in Step~2 or lies in \((1+\tau)B_j\) after Step~3 since \(\sqrt{1+\theta}\le 1+\tau\). Consider any point \(y\in(1+\tau)B_i\) from a ball discarded in Step~4 (so \(s_i<\tau s_j/8\)). By the triangle inequality and the singleton bound \(\|c_i-p\|\le\sqrt{1+\theta}\,s_i\) from the creation of \(g_i\),
\[
 \|y-p\|
 \le\|y-c_i\|+\|c_i-p\|
 \le(1+\tau+\sqrt{1+\theta})s_i
 <3\tau s_j/8,
\]
since \(1+\tau+\sqrt{1+\theta}<3\) for \(\tau\le1/32\). Applying the triangle inequality again with \(\|p-c_j\|\le\sqrt{1+\theta}\,s_j\) gives
\[
 \|y-c_j\|
 \le\|y-p\|+\|p-c_j\|
 <(3\tau/8+\sqrt{1+\theta})s_j
 \le(1+\tau)s_j,
\]
where the last step uses \(\sqrt{1+\theta}\le1+\theta/2\le1+\tau/64\), so \(3\tau/8+\sqrt{1+\theta}\le1+25\tau/64\le1+\tau\). Hence every discarded expansion is contained in \((1+\tau)B_j\), and by induction the maintained expanded balls cover \(P\).

\paragraph*{Growth of successive radii.}
Suppose a missed point \(x\) triggers creation of \(g_j\), and let \(g_i\) be the previously newest stored function. Let \(u=\sqrt{1+\theta}\,s_j\). If \(s_i>0\), then \(s_i^2+\|c_i-c_j\|^2\le u^2\) implies \(u\ge s_i\) and \(u-s_i\le\sqrt{u^2-s_i^2}\). Combining the missed-point condition with the triangle inequality, \(\|x-c_j\|\le u\), and \(\|c_j-c_i\|\le\sqrt{u^2-s_i^2}\) yields
\[
 (1+\tau)s_i<\|x-c_i\|
 \le u+\sqrt{u^2-s_i^2}
 \le s_i+2\sqrt{u^2-s_i^2}.
\]
Subtracting \(s_i\), squaring, and substituting \(u^2=(1+\theta)s_j^2\) gives
\[
 \frac{s_j^2}{s_i^2}
 >\frac{1+\tau^2/4}{1+\theta}
 \ge1+\tau^2/8,
\]
since \((1+\tau^2/4)-(1+\tau^2/8)(1+\tau^2/32)=3\tau^2/32-\tau^4/256>0\) for \(\tau\le1/32\).

The first arrival distinct from \(p\) produces a positive radius (and discards the initial radius-zero function in Step~4). Thereafter creation radii strictly increase by at least \(\sqrt{1+\tau^2/8}\) per miss, while Step~4 keeps every surviving radius at least \(\tau/8\) times the newest one. Hence only \(O(\tau^{-2}\log(1/\tau))\) functions survive at any time. Since each stores a center and a scalar, the total space (including \(p\) and query workspace) is \(O(d\e^{-2}\log(1/\e))\).

\paragraph*{Approximation factor.}
Let \(S=\max_i s_i\). If \(S=0\), center motion and coverage imply all points coincide at \(p\), so \(B(p,0)\) is exact. For \(S>0\), the center-motion bound implies \(\|c_i-c_j\|\le(1+\tau)S\le2S\) for all surviving pairs, so scale \(S\) is valid in Lemma~\ref{l:decode}. Combining Lemma~\ref{l:perturbed} (with \(\delta=\tau\)) and the additive error \(\tau S\) of Lemma~\ref{l:decode} bounds the returned radius by
\[
 \left(\kappa+2\tau+
       \frac{2\tau+\tau^2}{4(\kappa-1)}\right)S
 \le(\kappa+6\tau)S
 \le(\kappa+\e)\rad(P),
\]
using \(\kappa-1>1/5\) and \(\tau\le1/32\) (which give \(2+(2+\tau)/(4(\kappa-1))<23/4<6\)) together with \(S\le\rad(P)\) and \(\tau=\e/32\).

\paragraph*{Worst-case update time.}
Each oracle call in Step~3 scans \(O(\tau^{-2}\log(1/\tau))\) functions, and Algorithm~\ref{alg:quadratic} makes \(O(\theta^{-2})=O(\tau^{-4})\) calls, taking \(O(d\tau^{-6}\log(1/\tau))\) time per miss. Coverage tests, list pruning, and Lemma~\ref{l:decode} take \(O(d\tau^{-4}\log(1/\tau))\) time, yielding the claimed worst-case update time.
\end{proof}

\paragraph*{Bounded-precision inputs.}
The real-RAM bound above counts arithmetic words. On the bounded-spread rational inputs of Theorem~\ref{t:hard}, the same algorithm uses polylogarithmically many bits at fixed accuracy. Indeed, by the singleton bounds and triangle inequality, the first positive radius is at least the first nonzero pairwise distance divided by \(2\sqrt{1+\theta}\), while every subsequent radius grows by a fixed factor and remains bounded by the input diameter; bounded spread therefore bounds the total number of misses by \(O_{\e,\alpha}(1)\), independently of stream length. Choosing rational tolerances within the accuracy slack keeps every mixture coefficient, stored center, and squared radius exact and rational, with inner products adding \(O(\log d)\) to bit lengths and each miss growing denominator bit lengths by \(O_\e(1)\) across the \(O_{\e,\alpha}(1)\) misses. Squaring the coverage and removal tests avoids square roots during streaming, so the stored state consists solely of \(p\) and the rational pairs \(\{(c_i,s_i^2)\}\), while the output ball from Lemma~\ref{l:decode} is computed and rounded outward within the remaining slack at query time. Thus coordinates of polylogarithmic bit precision in logarithmic dimension yield a summary of polylogarithmic bit size, matching the finite-precision model of Theorem~\ref{t:hard}.

\paragraph*{Relation to the guarded ball cover.}
Our sharp enclosure inequality also improves the approximation analysis of the guarded ball cover of Halld\'orsson, Matsakis, and Vesel\'y~\cite[Theorem~5 and Corollary~8]{hmv}. In its exact-MEB implementation, each ball is the minimum enclosing ball of an earlier support whose points are either still retained or represented by the first point within a small fraction of the later radius, so Lemmas~\ref{l:minball} and~\ref{l:perturbed} apply directly while preserving the space bound. Algorithm~\ref{alg:insertion} gives a self-contained implementation with the stated worst-case update time.

\section{Sliding windows}\label{s:fifo}
The insertion-only algorithm relies on old points to maintain lower bounds forever, whereas in a
sliding window every support point used for that purpose must remain unexpired. We therefore
maintain a family of candidate initial supports so that one can always be selected after
expiration: its initial ball accounts for earlier points still in the window, and its forward scan
has processed every later arrival.

\begin{theorem}\label{t:headline}
There is an absolute constant \(C>0\) such that for every window length \(N\ge1\) and accuracy
parameter \(\e\in(0,1]\), there is a deterministic one-pass algorithm maintaining a
\((\kappa+\e)\)-approximate enclosing ball for the current window of at most \(N\) points in
\(\mathbb R^d\) using at most
\[
       d H (C/\e)^{C/\e}
\]
space, where \(H=1+\log\alpha\) is the spread quantity defined in Section~\ref{s:prelim}.
\end{theorem}

We first fix a positive radius guess \(r\) and describe the supports and forward scans maintained
for that guess, then describe how to maintain the grid of guesses as new scales appear. Let \(t\)
denote the number of arrivals so far and let \(T=\max\{0,t-N\}\), so the current window consists of
all occurrences with timestamps strictly greater than \(T\); we call these occurrences
\emph{unexpired} and all earlier ones \emph{expired}. Throughout this section, we set
\(\tau=\e/64\).

\subsection{Forward scans from an initial support}
For \(r>0\) and \(\tau\in(0,1]\), a \emph{forward scan} starts when a finite support \(K_0\) of
occurrences (with positive integer timestamps) becomes available; its \emph{start time} is the
latest timestamp in \(K_0\). The scan stores \(K_0\), \(\meb(K_0)\), and the successive minimum
enclosing balls obtained by adding later support points. On each subsequent arrival \(x\) (with
timestamp strictly greater than the start time, in nondecreasing order), if the scan has not failed
it checks whether \(\|x-c\|\le s+\tau r\) for some stored ball \(B(c,s)\). If so, it makes no
change; otherwise it appends \(x\) to its cumulative support and appends the new minimum enclosing
ball. The scan \emph{fails} as soon as its cumulative support radius exceeds \(r\) (including
initially if \(\rad(K_0)>r\)), and is \emph{successful} while it has not failed. A failed scan
ignores all further arrivals.

Suppose a miss increases the support radius from \(a\) to \(a'\le r\). By Lemma~\ref{l:minball}
and the triangle inequality,
\[
       a+\tau r<a'+\sqrt{a'^2-a^2}.
\]
Setting \(q=\sqrt{a'^2-a^2}\), we have \(a'-a\le q\) since \(a'\ge a\ge 0\), so \(\tau r<2q\) and
hence
\[
       a'^2-a^2>\tau^2r^2/4.
\]
Because the squared support radius stays at most \(r^2\), a successful scan adds only
\(O(\tau^{-2})\) occurrences beyond \(K_0\). Its stored balls \(B(c,s)\) cover every post-start
arrival with additive error \(\tau r\), and their cumulative supports are nested, so
Theorem~\ref{t:geometry} applies to the unexpanded balls. Lemma~\ref{l:minball} computes each
support ball exactly from its \((|K_0|+O(\tau^{-2}))\)-point support within the claimed space
bound.

\subsection{A short witness or a smaller enclosing ball}
To subdivide a group of points while recording evidence whenever a completed part has large radius,
we use the following center-update lemma.

\begin{lemma}[Updates of one center]\label{l:updates}
Fix a scale \(p>0\) and a stretch \(a>1\). We count the first point as the first \emph{exception}
and place the center there. An arrival is an exception if it lies outside the ball of radius \(ap\)
around the current center; on the \(i\)-th exception (\(i\ge 2\)), we move the current center a
fraction \(2/(i+1)\) toward the exception. If the number of exceptions reaches
\[
                  L=\left\lceil\frac{4a^2}{a^2-1}\right\rceil,
\]
then those \(L\) exceptions do not fit in any ball of radius \(p\).
\end{lemma}
\begin{proof}
Suppose for contradiction that all \(L\) exceptions lie in \(B(z,p)\). Let \(v_i\) denote the
center after the \(i\)-th exception and let \(q_i=\|v_i-z\|^2/p^2\). At the \(i\)-th exception
(\(i\ge 2\)), with weight \(\lambda=2/(i+1)\), the arriving point lies within distance \(p\) of
\(z\) and farther than \(ap\) from \(v_{i-1}\). Expanding \(\|v_i-z\|^2\) by the squared-distance
identity for a convex combination and dividing by \(p^2\) yields
\[
 q_i+a^2-1
 \le (1-\lambda)(q_{i-1}+a^2-1)+\lambda^2a^2.
\]
We claim by induction that
\[
                    q_i+a^2-1\le\frac{4a^2}{i+1}
\]
for every \(i\ge 1\). For \(i=1\), \(v_1\) lies in \(B(z,p)\), so \(q_1\le 1\) and the left-hand
side is at most \(a^2<2a^2\). For \(i\ge 2\), substituting the inductive hypothesis gives
\[
 (1-\lambda)\frac{4a^2}{i}+\lambda^2a^2
 =4a^2\left(\frac{i-1}{i(i+1)}+\frac1{(i+1)^2}\right)
 =4a^2\frac{i^2+i-1}{i(i+1)^2}
 \le\frac{4a^2}{i+1}.
\]
At \(i=L\), the definition of \(L\) gives \(4a^2/(L+1)<a^2-1\), forcing \(q_L<0\), a
contradiction.
\end{proof}

\subsection{Selecting an initial support inside the window}
We first present the selection procedure with a uniform radius decrease at every recursive step;
the next subsection reduces the recursion depth.

\begin{figure}[t]
\centering
\begin{tikzpicture}[x=.97cm,y=1cm,font=\small]
\fill[black!6] (0,0) rectangle (3.4,.46);
\fill[teal!11] (3.4,0) rectangle (8.35,.46);
\fill[black!6] (8.35,0) rectangle (12.2,.46);
\draw[black!60] (0,0) rectangle (12.2,.46);
\foreach \x in {3.4,8.35} \draw[black!75] (\x,0)--(\x,.46);
\foreach \x in {4.45,5.85,7.25} \draw[teal!50!black] (\x,0)--(\x,.46);
\node[above] at (1.7,.47) {earlier points};
\node[above] at (5.875,.47) {latest completed segment};
\node[above] at (10.275,.47) {open segment};
\draw[densely dashed,black!75] (1.9,-.30)--(1.9,.47);
\node[below] at (1.9,-.30) {\(T_1\)};
\draw[densely dashed,black!75] (5.15,-.30)--(5.15,.47);
\node[below] at (5.15,-.30) {\(T_2\)};
\foreach \x in {3.48,4.53,5.95,7.33,8.29} \fill[teal!70!black] (\x,.23) circle (.055);
\draw[->,teal!70!black,line width=.8pt] (8.35,-.19)--(12.2,-.19);
\node[below] at (10.275,-.19) {scan starting from \(K\)};
\end{tikzpicture}
\caption{Selecting an initial support at a recursive node with two possible window cutoffs \(T_1\)
and \(T_2\) and latest completed witness \(K\) (dots). At \(T_1\), the completed segment lies
entirely in the window, so \(K\) accounts for earlier points in the parent ball and its scan has
read all later arrivals. At \(T_2\), the query descends into the first phase containing an
unexpired point.}\label{fig:fifo}
\end{figure}
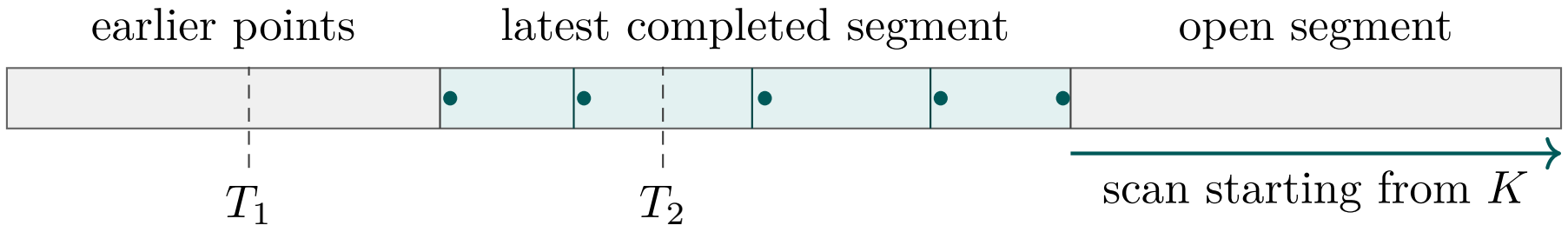

\begin{lemma}[Selecting an initial support]\label{l:initial}
There are absolute constants \(C,C'>0\) such that for every window length \(N\ge1\), fixed guess
\(r>0\), and \(\e\in(0,1]\) with \(\tau=\e/64\), we can deterministically maintain forward scans
online using at most \(d(C/\tau)^{C/\tau^2}\) space, with the following property. Initially
nothing is stored; on each arrival, existing scans advance on the new arrival and any newly started
scan begins at that arrival using retained occurrences and the new arrival. After at least one
arrival, a query either rejects or selects a maintained scan. Whenever the current window fits in a
radius-\(r\) ball, the query selects a scan. Every selected scan is successful and has a nonempty
unexpired initial support of at most \(C'/\tau^2\) occurrences; every window occurrence through its
start time lies in the additive \(\tau r\)-enlargement of its first ball, and every strictly later
occurrence has been processed by the scan.
\end{lemma}
\begin{proof}
We partition the stream hierarchically into consecutive segments of decreasing enclosing radii,
retaining at each level only the current open segment and the most recently completed segment so
that a query can descend to an unexpired witness or singleton without skipping any point in the
window.

\paragraph*{The root partition.}
We partition arrivals at guess \(r\) into consecutive segments. Each segment begins with its first
point as an anchor, and this anchor together with every subsequent arrival within distance \(2r\)
of it enters its regular group. The first arrival farther than \(2r\) from the anchor closes the segment as a
trailing singleton group, and the next arrival starts a new segment. We retain only the open
segment and the most recently completed segment. Because every completed segment contains two
points more than \(2r\) apart, if the most recently completed segment lies entirely inside the
window, the query rejects \(r\). Otherwise every discarded segment has expired, so it suffices to
find an initial support for the earliest retained regular group or singleton intersecting the
window (a singleton starts its own scan immediately).

\paragraph*{The recursive partition.}
Consider a regular group contained in a fixed ball \(B(o,R)\) with \(R\le2r\), and set the uniform
decrease parameter \(h=\tau r/4\). If \(R\le2h\), this group is terminal: we retain only its latest
occurrence and a scan starting there, whose radius-zero ball covers the entire group within
diameter \(2R\le\tau r\).

Otherwise we choose the smaller target radius \(p\) and stretch \(a\) by
\[
                  p^2=R^2-h^2,\qquad a=1+h^2/(32r^2),
\]
and run the procedure of Lemma~\ref{l:updates} on consecutive segments of the group, restarting
each time a segment reaches \(L\) exceptions. Each exception forms a singleton group, and between
consecutive exceptions the center stays fixed, so the intervening contiguous \emph{phase} lies in a
fixed ball of radius \(ap\). We apply the same recursive construction to each phase.

Since \(R\le2r\) and \(h=\tau r/4\le r/256\), we have \((a^2-1)R^2\le h^2/2\), and therefore every
phase satisfies
\[
          (ap)^2\le R^2-h^2/2.
\]
When a segment closes, let \(K\) be its set of \(L\) exceptions; Lemma~\ref{l:updates} ensures
\(\rad(K)>p\), and we start a witness scan from \(K\) as soon as its last exception arrives. At
each recursive node we retain only the open segment and the most recently completed segment,
together with their phases, singleton scans, and completed witness scan.

\paragraph*{The query rule.}
At the current recursive node (see Figure~\ref{fig:fifo}), if the newest completed segment lies
entirely inside the window, we select its witness scan. Let \(B(z,s)=\meb(K)\). Since \(K\subseteq
B(o,R)\) and \(\rad(K)>p\), we have \(p<s\le R\), and Lemma~\ref{l:minball} yields
\[
                 \|z-o\|\le\sqrt{R^2-s^2}\le h.
\]
Moreover, \(s^2\ge R^2-h^2\) implies \(R-s\le h\). By the triangle inequality, every point in
\(B(o,R)\) lies within distance \(R+\|z-o\|\le s+2h\) of \(z\), so the first ball of the witness
scan covers all earlier window points in the parent group with additive allowance \(2h=\tau r/2\).

If the newest completed segment is not entirely inside the window, every earlier discarded segment
has expired. We descend into the earliest retained phase or singleton that still intersects the
window, stopping at the latest occurrence of any terminal group. Because phases are contiguous in
arrival order, the descent never skips an unexpired earlier point and terminates at an unexpired
witness or singleton with additive allowance at most \(\tau r\). Finally, if the resulting
candidate scan has failed, the query rejects \(r\).

\paragraph*{Processing future arrivals and space bound.}
Every retained scan receives every subsequent arrival at guess \(r\), even after its own phase
closes. On an arrival, we first advance all existing scans and then start any new scans whose
supports have just been completed; at a terminal group we replace the previous singleton scan by
one starting at the newest arrival. We discard a scan only when its enclosing record is discarded
by the partition. Thus every scan needed by the query rule is maintained, and whenever the window
fits in a radius-\(r\) ball, all points in the selected initial support and all later arrivals lie
in that ball, so the selected scan cannot have failed.

Each recursion level reduces \(R^2\) by at least \(h^2/2\) starting from \(R^2\le 4r^2\), giving
depth \(O(\tau^{-2})\). By Lemma~\ref{l:updates}, each segment has \(O(\tau^{-2})\) exceptions
and phases, and each node keeps at most two segments. Each scan stores its initial support of size
\(O(\tau^{-2})\) together with \(O(\tau^{-2})\) additional points and balls. Multiplying these
bounds gives the claimed space.
\end{proof}

\subsection{Extra allowance for the first ball}
The preceding construction already attains every factor larger than \(\kappa\), but its recursion
depth is quadratic in \(1/\tau\). Only the first ball of the selected scan accounts for earlier
points it did not read; we exploit this asymmetry to reduce the depth to \(O(1/\tau)\).

We normalize the radius guess to one and let \(\eta\in(0,1/64]\). We set \(\rho=\kappa+\eta\) for
the target enclosing radius, \(x_0=\rho/2\) for its variational breakpoint, and fix absolute
constants \(c_0=2^{-16}\) and \(c=2^{-19}=c_0/8\).

\begin{lemma}[Enlarging only the first ball]\label{l:firstslack}
Consider minimum enclosing balls \(B(z_1,s_1),\allowbreak\ldots,\allowbreak B(z_k,s_k)\) of nested
finite supports \(P_1\subseteq\cdots\subseteq P_k\) in \(\mathbb R^d\) (\(k\ge 1\)), with maximum
radius at most one. Writing \(s=s_1\), if we enlarge only the first radius additively by
\begin{equation}\label{eq:firstslack}
                   \delta_s=c\bigl(\eta^{2/3}+(s-x_0)^2\bigr),
\end{equation}
then \(B(z_1,s_1+\delta_s)\) and \(B(z_2,s_2),\ldots,B(z_k,s_k)\) all lie in a common ball
\(B(v,\rho)\) for some \(v\in\mathbb R^d\).
\end{lemma}
\begin{proof}
Consider any probability weights in the dual identity~\eqref{eq:dual}, let \(w\in[0,1]\) be the
weight on the first ball, and let \(m\) be the resulting survival function (with \(m_*\) the
minimizer from the proof of Theorem~\ref{t:geometry}). Using \(\ln(2/\kappa)=1/2\) in the
evaluation of \(D_\rho(m_*)\), together with \(\ln(\rho/\kappa)\ge(\rho-\kappa)/\rho=\eta/\rho\)
and \(\rho>\kappa>6/5\), gives the uniform deficit bound
\[
 D_\rho(m_*)=\frac{\rho^2}{2}\ln(\rho/\kappa)\ge\frac{\rho\eta}{2}\ge\frac35\eta.
\]

Completing the square in the integrand of \(D_\rho(m)-D_\rho(m_*)\) yields \(2x(m(x)-m_*(x))^2\)
for \(x>x_0\) and \(2x(m(x)-1)^2+4(x_0-x)(1-m(x))\) for \(x\le x_0\). Since \(s\in[0,1]\) is the
smallest radius, \(m\) is nonincreasing with \(m(x)=1\) on \([0,s)\) and \(m(x)\le1-w\) on
\((s,1]\). We claim that every such \(m\) satisfies
\[
 D_\rho(m)-D_\rho(m_*)\ge c_0w\bigl(w^2+(s-x_0)^2\bigr).
\]
This is trivial for \(w=0\); for \(w>0\), we consider three cases for the position of \(s\)
relative to \(x_0\).

\begin{itemize}
\item \emph{Case 1: \(s\le x_0\).} Integrating \(4(x_0-x)(1-m(x))\ge 4w(x_0-x)\) over \((s,x_0]\)
contributes at least \(2w(x_0-s)^2\). Furthermore, the interval \([x_0+w/16,x_0+w/8]\) lies in
\((s,1]\) (as \(x_0\le(\kappa+1/64)/2<0.62\)). On it, \(x_0\ge 3/5\) implies
\(m_*(x)=x_0/x\ge 1-w/4\), so \(m_*(x)-m(x)\ge 3w/4\). Integrating \(2x(m_*(x)-m(x))^2\) over this
interval (using \(2x\ge 6/5\)) contributes at least \((w/16)(6/5)(3w/4)^2=27w^3/640\).

\item \emph{Case 2: \(s-x_0\ge w/16\).} Writing \(u=s-x_0>0\), on \((x_0,s)\) we have \(m(x)=1\),
so integrating \(2x(1-x_0/x)^2=2(x-x_0)^2/x\ge 2(x-x_0)^2\) over \((x_0,s)\) contributes at least
\(2u^3/3\). Since \(w\le 16u\), we have \(w^3+wu^2\le(4096+16)u^3=4112u^3\), and
\((2/3)/4112>2^{-16}=c_0\).

\item \emph{Case 3: \(0<s-x_0<w/16\).} The interval \([x_0+w/16,x_0+w/8]\) still lies above \(s\),
again contributing at least \(27w^3/640\). Since \(w(s-x_0)^2<w^3/256\), this exceeds
\(c_0w(w^2+(s-x_0)^2)\).
\end{itemize}

Combining the uniform and additional deficits yields
\[
 D_\rho(m)\ge c_0\bigl(\eta+w^3+w(s-x_0)^2\bigr)
             \ge c_0w\bigl(\eta^{2/3}+(s-x_0)^2\bigr),
\]
where the second inequality holds because \(\eta\ge w\eta^{2/3}\) when \(w\le\eta^{1/3}\) and
\(w^3>w\eta^{2/3}\) otherwise. Enlarging the first radius by \(\delta_s\) increases the dual
objective~\eqref{eq:dual} by \(w\bigl((\rho-s)^2-(\rho-s-\delta_s)^2\bigr)\le 2\rho w\delta_s\).
Since \(\rho<5/4\) and \(c=c_0/8\), we have \(2\rho w\delta_s<D_\rho(m)\). Moreover,
\(\delta_s<c<\kappa-1\), so \(s+\delta_s<\rho\). Hence the dual enclosure identity holds for the
enlarged radii, proving the lemma.
\end{proof}

\subsection{Depth and choice of parameters}
Continuing with normalized radius guess one, we set \(c_1=c/64\) and \(R_0=c/16\). At a recursive
node with parent radius \(R>R_0\), we replace the uniform decrease of Lemma~\ref{l:initial} with
\[
 h(R)=\min\bigl\{R/4,\ c_1\min\bigl(1,\eta^{2/3}+(R-x_0)^2\bigr)\bigr\},
\]
using the same witness procedure with \(p^2=R^2-h(R)^2\) and \(a=1+h(R)^2/32\). At any node with
\(R\le R_0\), we stop and use the latest occurrence as the initial support.

At a terminal node (\(R\le R_0\)), the parent diameter is at most \(2R_0=c/8<\delta_0\), since
\(x_0\ge 3/5\) implies \(\delta_0\ge 9c/25\). At a recursive node with \(R>R_0\), a selected
witness of radius \(s\in[0,R]\) satisfies \(R-s\le h=h(R)\) by the stability bound of
Lemma~\ref{l:initial}, so
\[
 \eta^{2/3}+(R-x_0)^2
       \le2\bigl(\eta^{2/3}+(s-x_0)^2\bigr)+2h^2.
\]
Multiplying by \(c_1\), using \(h\le c_1(\eta^{2/3}+(R-x_0)^2)\) and \(2c_1h^2\le h/2\) (as
\(h\le c_1\le1/2\)), gives
\[
                  2h\le8c_1\bigl(\eta^{2/3}+(s-x_0)^2\bigr)
                       \le\delta_s.
\]
Thus the additive first-ball allowance is always within the bound of Lemma~\ref{l:firstslack}.

To bound the recursion depth, note that for every \(R\in(R_0,2]\) we have \(h\le c_1<1/128\), so
the phase-radius bound of Lemma~\ref{l:initial} gives \((ap)^2\le R^2-h^2/2\). Since \(R+ap\le 4\),
factoring yields \(R-ap\ge h^2/8\). On \((R_0,2]\), \(h(R)\) is within absolute constant factors of
\(\min\{1,\eta^{2/3}+(R-x_0)^2\}\). Inside the central band \(|R-x_0|\le\eta^{1/3}\), each step
decreases \(R\) by \(\Omega(\eta^{4/3})\), allowing \(O(\eta^{-1})\) levels. For each integer
\(j\ge 0\), in the shell \(2^j\eta^{1/3}\le|R-x_0|\le2^{j+1}\eta^{1/3}\) each step decreases \(R\)
by \(\Omega(16^j\eta^{4/3})\), allowing \(O(1+2^{-3j}/\eta)\) levels. Summing over both sides of
\(x_0\) (with at most \(O(\log(1/\eta))\) shells and constant depth outside) gives \(O(\eta^{-1})\)
total levels.

Every node maintains polynomially many phases and scans in \(1/\eta\): since
\(h=\Omega(\eta^{2/3})\), Lemma~\ref{l:updates} creates \(O(\eta^{-4/3})\) exceptions per
segment, and each forward scan adds \(O(\tau^{-2})\) points. Taking \(\eta=\tau\), the space per
guess is therefore \(d(C/\tau)^{C/\tau}\).

The algorithm does not need exact real values of \(x_0\) or \(\eta^{2/3}\). We pick a rational
\(\widehat x\) with \(|\widehat x-x_0|\le\eta/100\) and a rational \(\widehat a\) satisfying
\(\eta^{2/3}\le\widehat a\le2\eta^{2/3}\) (verified via \(\eta^2\le\widehat a^3\le8\eta^2\)), and
compare
\[
 W=\eta^{2/3}+(R-x_0)^2,\qquad
 \widehat W=\widehat a+(R-\widehat x)^2.
\]
Using \((R-x_0)^2\le2(R-\widehat x)^2+2(\eta/100)^2\) and the symmetric inequality with \(x_0\) and
\(\widehat x\) swapped absorbs the breakpoint error into \(\eta^{2/3}\), yielding
\(W/3\le\widehat W\le3W\). Rounding \(u=\min\{R/4,(c_1/4)\min(1,\widehat W)\}\) down to a power of
two \(2^k\in[u/2,u]\) produces a decrease parameter in \([h(R)/24,h(R)]\) using only arithmetic and
comparisons, preserving every allowance while changing the depth by only a constant factor.

\subsection{Maintaining radius guesses}\label{s:model}
We complete the algorithm by maintaining a dynamic grid of guesses without knowing the spread in
advance. We maintain a two-location cache storing the latest occurrence at each of the two most
recently seen distinct locations, updated by recency on each arrival. If the older cache entry has
expired, all unexpired points coincide at one location and the query is answered exactly.

We also track \(m_t\), the smallest positive distance observed so far between an arrival and either
of the two cache locations immediately preceding it; whenever both current cache entries remain in
the window, the optimum radius is at least \(m_t/2\). Retaining the first stream point \(o\) and
tracking \(M_t=\max_{i\le t}\|x_i-o\|\) (where \(x_i\) is the \(i\)-th arrival) guarantees that all
arrivals through time \(t\) lie in \(B(o,M_t)\).

At the first positive distance comparison, we anchor a geometric grid of ratio \(1+\tau\) at a
rational power of \(2\) (selected by comparing the squared distance against powers of \(4\)) and
maintain every grid guess \(r\) from the floor of \(m_t/2\) through the ceiling of \(2M_t/\tau\).
Since \(m_t\) is nonincreasing and \(M_t\) is nondecreasing, guesses are only added, and the total
number of guesses is \(O((H+\log(1/\tau))/\tau)\). Whenever the window has positive optimum radius,
the grid contains a guess \(r\) between the optimum and its \((1+\tau)\)-multiple.

\paragraph*{Initializing a new low guess.}
When a new guess \(r\) is added below the previous grid floor, we replay the saved cache entries in
chronological order (with their original timestamps) before processing the triggering arrival. If
there are two cached entries, their distance exceeds \(2r\) because \(r\) lies below the previous
floor. We record their timestamps: any query for which the older entry remains unexpired rejects
\(r\), since both points lie in the window and cannot fit in a radius-\(r\) ball. After that older
timestamp, every earlier arrival was at the newer cached location, whose latest copy was replayed,
so every point relevant to a feasible query is represented.

\paragraph*{Initializing a new high guess.}
When a new guess \(r\) is added above the previous upper grid endpoint, we replay only the newest
prior occurrence \(p\) (with its timestamp). Every omitted prior point lies within distance
\(2M_{t-1}\le\tau r\) of \(p\) by the triangle inequality through \(o\), and if any omitted point
remains in the window then \(p\) does as well. We therefore add an extra allowance of \(\tau r\)
when querying such a guess. (At the very first positive comparison, all earlier points coincide, so
replaying \(p\) is exact.) Algorithm~\ref{alg:meb} summarizes the complete update and query
procedure.

\begin{algorithm}[htb]
\caption{Maintaining an enclosing ball over a sliding window}\label{alg:meb}
\algio{An arrival, or a query for window cutoff \(T\); all guesses with their recursive partitions
and forward scans.}
      {An updated summary, or an enclosing ball for the current window.}
\begin{steps}
\item \textbf{On arrival:} save the current two-location cache, then update the cache and the
      bounds \(m_t,M_t\). Initialize each newly added guess using the low- or high-guess replay
      rule on the saved cache.
\item At each guess, advance all successful scans on the new arrival, update the recursive
      partition, start any newly available singleton or witness scans, and discard scans of
      discarded records.
\item \textbf{On query:} if the window is empty, return \(B(0,0)\); if all window points coincide
      at one location \(x\), return \(B(x,0)\). Otherwise process each guess \(r\) as follows.
\item Apply the low-guess timestamp test and the root-segment test. At an unrejected guess, descend
      to select a witness or singleton scan, rejecting if the selected scan has failed.
\item Enlarge only the selected scan's first radius by its stored allowance (\(2hr\) for a witness,
      \(2R_0r\) for a terminal node, or \(0\) for a non-terminal singleton), and apply
      Lemma~\ref{l:decode} with scale \(r\) and accuracy \(\tau\).
\item Add \(\tau r\) for post-start scan coverage and, for a high-initialized guess, another
      \(\tau r\) for omitted earlier points. Return the smallest resulting ball among all
      unrejected guesses.
\end{steps}
\end{algorithm}

\paragraph*{Approximation and space bounds.}
Every unrejected guess produces a ball covering the current window, by the initial-support, scan,
and replay allowances. At a feasible guess \(r\), the selected support is unexpired, its scan
succeeds, and its stored centers have diameter at most \(2r\) (all lie in the convex hull of the
final support, which fits in a radius-\(r\) ball). Lemma~\ref{l:firstslack} bounds the optimal
enclosure of the chain (including the enlarged first ball) by \((\kappa+\eta)r\), while
Lemma~\ref{l:decode}, post-start coverage, and a possible high-guess replay each add at most
\(\tau r\). For the grid guess \(r\) rounding the optimum upward by at most \(1+\tau\), setting
\(\eta=\tau=\e/64\) bounds the approximation factor by
\[
       (\kappa+\eta+3\tau)(1+\tau)
          =(\kappa+4\tau)(1+\tau)
          \le\kappa+6\tau
          \le\kappa+\e,
\]
using \(\kappa<5/4\) and \(\tau\le1/64\). Multiplying the per-guess space by the
\(O((H+\log(1/\tau))/\tau)\) guesses (noting \(H+\log(1/\tau)\le H(1+\log(1/\tau))\)) and absorbing
polynomial factors in \(1/\e\) into the constant \(C\) proves Theorem~\ref{t:headline}.

\paragraph*{Timestamps and bit space.}
For a fixed window length \(N\), the age of any expired timestamp can be capped at \(N\), with
relative order among \(S\) stored expired timestamps represented by ranks in
\(O(\log N+\log S)\) bits, avoiding dependence on total stream length. At fixed accuracy
and spread, the number of scales, recursion depth, witness size, and scan support size are all
bounded independently of stream length. Minimum enclosing balls solve Gram systems of bounded order, so on a rational grid inner products
add \(O(\log d)\) to bit lengths and bounded-order determinants keep bit lengths polynomial in the
input bit length and \(\log d\). Storing squared radii and squaring the exception, terminal, and
scan-coverage tests avoids nested square roots across the bounded recursion depth. Together with
rational center-update weights, rational grid anchors and ratios, rational breakpoint
approximations, and outward rounding of the final radius within the accuracy slack, this gives
polylogarithmic bit space on constant-spread rational inputs of polylogarithmic bit precision in
dimension \(O(\log N)\), matching Theorem~\ref{t:hard}.

\section{A streaming lower bound from contact points}\label{s:hard}
The enclosure theorem gives an upper bound for summaries formed from a chain of balls. Its
sharpness alone does not rule out a different streaming summary. We now turn the extremal geometry
into a lower bound against \emph{arbitrary} encodings of the input, including randomized encodings
that report only the radius. The construction presents many possible continuations before
revealing which continuation matters.

\begin{theorem}\label{t:hard}
Fix \(\gamma\in[1,\kappa)\). For every sufficiently large \(N\), there is a dimension
\(d=O_\gamma(\log N)\) such that any randomized one-pass algorithm with at most \(2^S\) internal
states and arbitrary internal randomness that reports a scalar \(\gamma\)-estimate of the minimum
enclosing radius with probability at least \(2/3\) on every \(N\)-point stream in \(\mathbb R^d\)
from the family below must satisfy \(S\ge N^{\Omega_\gamma(1)}\). In this family, streams have
spread bounded by a constant depending only on \(\gamma\), and rational coordinates using
\(O_\gamma(\log\log N)\) bits each across the sign and the reduced numerator and denominator.
Only the final query after \(N\) arrivals is used. In particular, the same bound holds for a
sliding-window algorithm of window length \(N\) queried at its first full window.
\end{theorem}

We prove the theorem in three steps. First, we construct a finite chain with explicit contact
points. Next, a branching family of chains gives two stream distributions whose enclosing radii
are separated but whose states are difficult to distinguish. Finally, a fixed linear map and
rational rounding reduce the dimension and coordinate precision while preserving that separation.

\subsection{An explicit extremal chain}\label{s:hard-chain}
Let \(h\ge 2\) be an integer, to be chosen as a function of \(\gamma\). For stages
\(1\le i\le h\), we define the geometric ratio \(q\), the increasing stage radii \(s_i\) ending at
\(s_h=1\), and the decreasing auxiliary sequence \(m_i\) by
\[
  q=\sqrt{h/(h-1)},\qquad s_i=q^{i-h},\qquad m_i=q^{1-i}.
\]
We define the candidate enclosure radius
\[
  \rho=(1+q^{-1})q^{1-h}
      =(1+\sqrt{1-1/h})(1-1/h)^{(h-1)/2},
\]
which tends to \(\kappa\) as \(h\to\infty\). We henceforth choose \(h\) so that \(\rho>\gamma\).

We set \(m_{h+1}=0\) and define weights \(w_i=m_i-m_{i+1}\) for \(1\le i\le h\). Since
\(m_1=1>m_2>\ldots>m_h>m_{h+1}=0\), every weight \(w_i\) is positive and they telescope to
\(\sum_{i=1}^h w_i=1\). Given orthonormal vectors \(e_1,\ldots,e_{h-1}\) in a real inner-product
space, we set \(t_i=\sqrt{s_{i+1}^2-s_i^2}\) for \(1\le i\le h-1\), initialize \(c_1=0\), and
recursively define
\[
  c_{i+1}=c_i+t_i e_i\qquad(1\le i\le h-1).
\]
We then define the weighted center
\[
  v=\sum_{i=1}^h w_i c_i
   =\sum_{j=1}^{h-1} m_{j+1}t_j e_j,
\]
where the second equality interchanges the sums and uses \(\sum_{i=j+1}^h w_i=m_{j+1}\).

\begin{lemma}[Contact points of an extremal chain]\label{l:contact-chain}
For any integer \(h\ge 2\) and orthonormal vectors \(e_1,\ldots,e_{h-1}\in\mathbb R^d\), each ball
\(B(c_i,s_i)\) of the chain above is internally tangent to \(B(v,\rho)\) at \(p_i=c_i+s_i u_i\),
where \(u_i=(c_i-v)/(\rho-s_i)\). Specifically, for every \(1\le i\le h\), we have
\(0<s_i<\rho\), \(B(c_i,s_i)\subseteq B(v,\rho)\), \(\|p_i-c_i\|=s_i\), \(\|p_i-v\|=\rho\), and
\[
  \|c_i-v\|=\rho-s_i.
\]
Moreover, there exist positive weights \(a_1,\ldots,a_h\) summing to \(1\) such that
\(\sum_{i=1}^h a_i p_i=v\), which implies
\(\frac12\sum_{i,j=1}^h a_i a_j\|p_i-p_j\|^2=\rho^2\) and \(\rad(\{p_1,\ldots,p_h\})=\rho\).
\end{lemma}
\begin{proof}
Since \((1+1/(h-1))^{h-1}<\mathrm e\), we have \((1-1/h)^{(h-1)/2}>\mathrm e^{-1/2}\); since
\(h\ge 2\), we also have \(1+\sqrt{1-1/h}\ge 1+1/\sqrt 2>\sqrt{\mathrm e}\) (as
\((1+1/\sqrt 2)^2=3/2+\sqrt 2>\mathrm e\)). Hence \(\rho>1=s_h\ge s_i>0\) for every
\(1\le i\le h\).

For each \(1\le j\le h-1\), we have
\(m_{j+1}^2 t_j^2=q^{-2j}(q^2-1)q^{2(j-h)}=(q^2-1)q^{-2h}\), and \((h-1)(q^2-1)=1\). Summing
along the orthonormal axes gives
\[
  \|c_1-v\|^2=\|v\|^2=(h-1)(q^2-1)q^{-2h}=q^{-2h}=(\rho-s_1)^2,
\]
using \(\rho-s_1=q^{-h}\). For \(1\le i\le h-1\), passing from \(c_i-v\) to \(c_{i+1}-v\)
changes only the \(e_i\)-coordinate from \(-m_{i+1}t_i\) to \((1-m_{i+1})t_i\), so
\[
  \|c_{i+1}-v\|^2-\|c_i-v\|^2
    =(1-2m_{i+1})(s_{i+1}^2-s_i^2)
    =(\rho-s_{i+1})^2-(\rho-s_i)^2,
\]
where the second equality expands the squares and applies the identity
\[
  m_{i+1}=\frac{\rho}{s_i+s_{i+1}},
\]
which follows directly from the definitions of \(q, s_i, m_i\), and \(\rho\). By induction,
\(\|c_i-v\|^2=(\rho-s_i)^2\) for every \(1\le i\le h\). Taking square roots (valid since
\(\rho>s_i\)) yields \(\|c_i-v\|=\rho-s_i\), and hence \(B(c_i,s_i)\subseteq B(v,\rho)\) by the
triangle inequality.

With \(u_i=(c_i-v)/(\rho-s_i)\), we have \(\|u_i\|=1\) and
\[
  p_i=c_i+s_i u_i=v+\rho u_i,
\]
so \(\|p_i-c_i\|=s_i\) and \(\|p_i-v\|=\rho\). We define positive weights \(a_1,\ldots,a_h\)
summing to \(1\) by normalizing \(w_i(\rho-s_i)>0\). Since
\(p_i-v=(\rho/(\rho-s_i))(c_i-v)\), the sum \(\sum_{i=1}^h a_i(p_i-v)\) is a positive
multiple of \(\sum_{i=1}^h w_i(c_i-v)=0\), so \(\sum_{i=1}^h a_i p_i=v\). By the
weighted-variance identity,
\[
  \frac12\sum_{i,j=1}^h a_i a_j\|p_i-p_j\|^2
    =\sum_{i=1}^h a_i\|p_i-v\|^2
    =\rho^2,
\]
and for every \(z\in\mathbb R^d\),
\[
  \sum_{i=1}^h a_i\|p_i-z\|^2
    =\rho^2+\|v-z\|^2
    \ge\rho^2.
\]
Thus every ball containing \(p_1,\ldots,p_h\) has radius at least \(\rho\), while \(B(v,\rho)\)
contains all of them, giving \(\rad(\{p_1,\ldots,p_h\})=\rho\).
\end{proof}

\subsection{A branching family of streams}
Fix integers \(b\ge 2\) and \(h\ge 2\), where \(b\) is the branching factor. We associate a
distinct standard basis vector with each edge of a full \(b\)-ary tree of depth \(h-1\), indexed
by nonempty prefixes of lengths \(1,\ldots,h-1\) over \(\{1,\ldots,b\}\). A root-to-leaf path
\(P\) specifies a chain whose displacement directions \(e_1(P),\ldots,e_{h-1}(P)\) are the basis
vectors of its successive edges. We write \(c_i(P)\), \(p_i(P)\), \(v(P)\), and \(u_i(P)\) for its
stage centers, contact points, weighted center, and contact directions for \(1\le i\le h\).

Suppose two paths \(P\) and \(Q\) share their prefix through stage \(i\in\{1,\ldots,h-1\}\) (their
first \(i-1\) edges), but choose different \(i\)-th edges, and let \(c_i=c_i(P)=c_i(Q)\). The
vector \(c_h(P)-c_i\) uses only future edges of \(P\), whereas \(p_i(Q)-c_i\) uses only the shared
prefix and future edges of \(Q\). These two sets of axes are disjoint, so
\begin{equation}\label{eq:wrongbranch}
  \begin{split}
  \|p_i(Q)-c_h(P)\|^2
    &=\|p_i(Q)-c_i\|^2+\|c_h(P)-c_i\|^2\\
    &=s_i^2+(1-s_i^2)=1,
  \end{split}
\end{equation}
by orthogonality, since \(\|p_i(Q)-c_i\|=s_i\) and
\(\|c_h(P)-c_i\|^2=\sum_{j=i}^{h-1}t_j^2=1-s_i^2\). Thus every wrong-edge contact lies in the unit
ball about \(c_h(P)\), regardless of how it continues.

\begin{figure}[htb]
\centering
\begin{tikzpicture}[x=1cm,y=1cm,font=\small]
\node[draw,rounded corners,inner sep=4pt] (a) at (0,1.65) {selected prefix through \(c_i\)};
\node[draw,rounded corners,inner sep=4pt,fill=teal!8] (b) at (-3.15,0) {next edge \(J_i\)};
\node[draw,rounded corners,inner sep=4pt,fill=black!4] (c) at (3.15,0) {a different next edge};
\draw[->,teal!65!black,thick] (a)--(b);
\draw[->,black!55] (a)--(c);
\node (d) at (-3.15,-1.15) {chosen continuation \(P\)};
\node (e) at (3.15,-1.15) {other continuations \(Q\)};
\draw[->,teal!65!black,thick] (b)--(d);
\draw[->,black!55] (c)--(e);
\node[align=center] at (-3.15,-2.05)
  {the selected bit decides whether\\the stage includes \(p_i(P)\)};
\node[align=center] at (3.15,-2.05)
  {all these contacts \(p_i(Q)\) fit in\\the unit ball about \(c_h(P)\)};
\end{tikzpicture}
\caption{A stage is streamed before its selected next edge is revealed. Every possible
continuation is represented, but wrong-edge contacts all fit in the same small ball. The diagram
shows the branching of the construction, not the Euclidean positions of its points.}
\label{fig:hard-branch}
\end{figure}
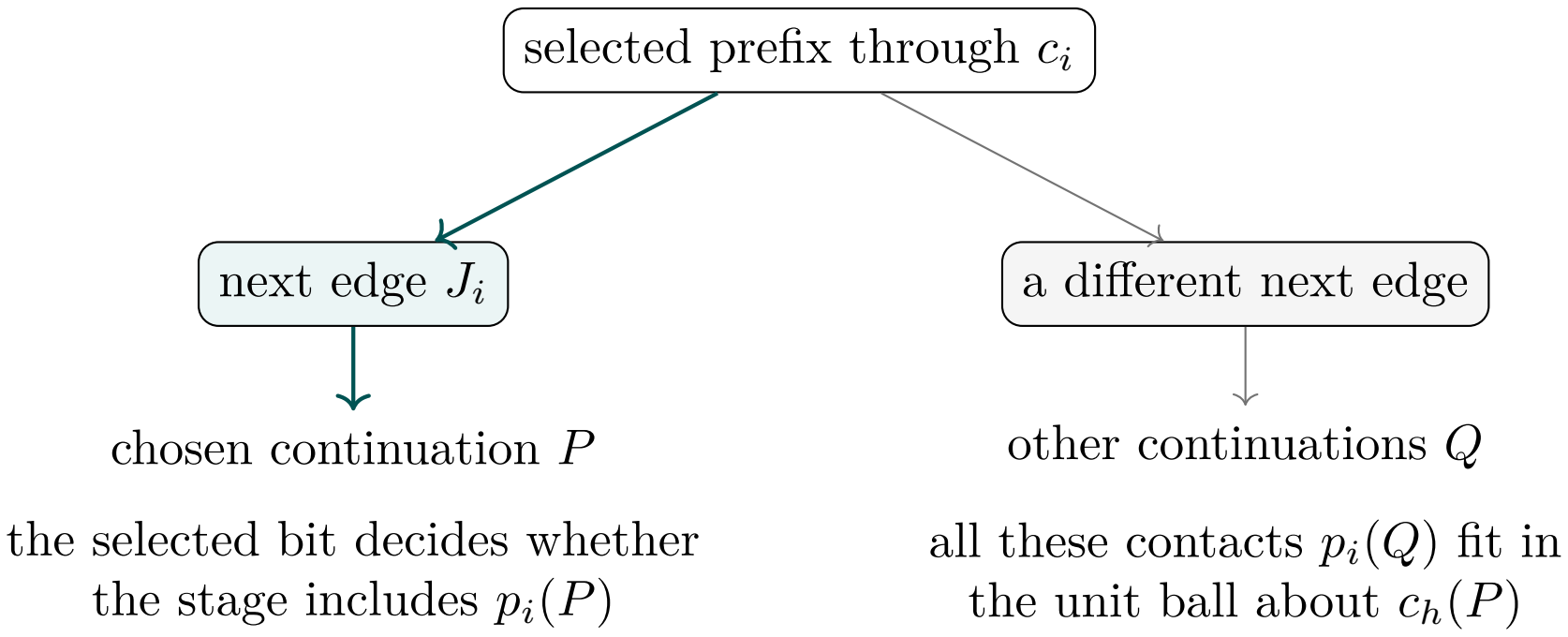

We draw a random path \(P\) by choosing independent uniform edge labels
\(J_1,\ldots,J_{h-1}\in\{1,\ldots,b\}\). At each stage \(i=1,\ldots,h-1\), the already selected
prefix \((J_1,\ldots,J_{i-1})\) ends at \(c_i\). We generate a fresh row of bits
\(X^{(i)}(1),\ldots,X^{(i)}(b)\), one per possible next edge, and enumerate every full descendant
path \(Q\) of this prefix without repetition in a fixed public order. For each such path \(Q\), we
stream its contact \(p_i(Q)\) if the bit on its next edge is \(1\), and \(c_i\) otherwise. Only
after this whole stage is streamed do we use \(J_i\) to advance the prefix
(Figure~\ref{fig:hard-branch}).

We define the \emph{small distribution} by fixing \(X^{(i)}(J_i)=0\) at every stage, and the
\emph{large distribution} by fixing \(X^{(i)}(J_i)=1\). Conditional on \(P\), in both
distributions all remaining row entries are independent fair bits, and different stages use fresh
randomness. Fixing a unit vector \(u\) perpendicular to every tree-edge axis, we finish the stream
by inserting \(p_h(P)\) and the terminal pair \(c_h(P)+u, c_h(P)-u\).

For every stream in the support of the small distribution, every selected-edge entry is the center
\(c_i\), and every other contact belongs to the closed unit ball about \(c_h(P)\)
by~\eqref{eq:wrongbranch}. All stage centers also belong to this ball, as do the three terminal
points. The terminal pair forces the minimum enclosing radius of the stream to be exactly \(1\).
For every stream in the support of the large distribution, the entry for the path \(P\) supplies
its contact at every stage, and the terminal points include \(p_h(P)\).
Lemma~\ref{l:contact-chain} therefore forces the minimum enclosing radius of the stream to be at
least \(\rho\).

\needspace{5\baselineskip}
\subsection{Information retained before the next edge is known}
We write \(H\) for Shannon entropy (and conditional entropy) and \(I\) for mutual information of
discrete random variables on countable alphabets, with \(0\log_2 0=0\), and
\(\operatorname{TV}(P,Q)=\sup_E|P(E)-Q(E)|\) (over measurable events \(E\)) for the total
variation distance between probability laws \(P\) and \(Q\). Entropies, mutual informations, and
relative entropies use base-two logarithms~\cite{coverthomas}.

\begin{lemma}[Information about an unannounced coordinate]\label{l:coordinate}
Let \(b\ge 1\) be an integer, and let \(X\in\{0,1\}^b\) be a row of \(b\) independent fair bits,
with coordinates \(X_1,\ldots,X_b\). Let \(S\ge 0\) be a real state budget, and let \(M\) be any
random variable taking at most \(2^S\) possible values. Let \(J\) be uniform on \(\{1,\ldots,b\}\),
independently of \((X,M)\). The total variation distance between the laws of \((M,J)\) conditioned
on \(X_J=0\) and \(X_J=1\) is at most \(\sqrt{2(\ln 2)S/b}\). The same statement applies after
conditioning on any positive-probability prior-history event under which these hypotheses hold.
\end{lemma}
\begin{proof}
Since the coordinates \(X_1,\ldots,X_b\) are independent, \(H(X)=\sum_{j=1}^b H(X_j)\), and
subadditivity of conditional entropy gives \(H(X\mid M)\le\sum_{j=1}^b H(X_j\mid M)\). Subtracting
yields
\[
  \sum_{j=1}^b I(X_j;M)\le I(X;M)\le H(M)\le S,
\]
using that \(M\) takes at most \(2^S\) values. Since \(J\) is uniform on \(\{1,\ldots,b\}\) and
independent of \((X,M)\), the selected bit \(X_J\) is fair and independent of \(J\), so
\[
  I(X_J;M,J)=I(X_J;M\mid J)=\frac1b\sum_{j=1}^b I(X_j;M)\le\frac Sb.
\]

Let \(P_0\) and \(P_1\) denote the conditional laws of \((M,J)\) given \(X_J=0\) and \(X_J=1\),
let \(P=\frac12(P_0+P_1)\) be their equal mixture, and let \(v=\operatorname{TV}(P_0,P_1)\). Then
\(\operatorname{TV}(P_0,P)=\operatorname{TV}(P_1,P)=v/2\). Applying Pinsker's inequality in base
two to each conditional law against \(P\) and averaging gives
\[
  I(X_J;M,J)
    =\frac12 D_{\mathrm{KL}}(P_0\|P)+\frac12 D_{\mathrm{KL}}(P_1\|P)
    \ge\frac{v^2}{2\ln 2},
\]
where \(D_{\mathrm{KL}}\) denotes base-two relative entropy. Combining the upper and lower bounds
on \(I(X_J;M,J)\) proves the lemma.
\end{proof}

Consider a randomized one-pass algorithm with state budget \(S\ge 0\) and arbitrary internal
randomness: it maintains an internal state in a finite set of cardinality at most \(2^S\), draws an
initial state before the stream, updates its state at each arrival from the arrival index, current
state, and arriving point, and reports a final real scalar from its terminal state. By conditioning
first on any shared random tape \(\omega\) independent of the stream (which fixes a deterministic
\(2^S\)-state algorithm) and averaging over \(\omega\) at the end by convexity of total variation
distance, it suffices to prove the total variation bound for deterministic \(2^S\)-state algorithms
(and in fact the argument below applies verbatim whenever each step uses fresh independent
randomness). For each \(k\in\{0,\ldots,h-1\}\), we define a hybrid distribution \(\mathcal H_k\)
following the stream construction above with \(X^{(i)}(J_i)=1\) for \(1\le i\le k\) and
\(X^{(i)}(J_i)=0\) for \(k<i\le h-1\), where \(J_1,\ldots,J_{h-1}\) are independent and uniform on
\(\{1,\ldots,b\}\), all non-selected row entries are independent fair bits with fresh randomness
across stages, and the stream ends with \(p_h(P)\) and \(c_h(P)\pm u\). Thus \(\mathcal H_0\) is
the small distribution and \(\mathcal H_{h-1}\) is the large distribution.

We compare the successive hybrids \(\mathcal H_{i-1}\) and \(\mathcal H_i\) for
\(1\le i\le h-1\). Because stages \(1,\ldots,i-1\) follow the same distribution in both hybrids,
the prefix \((J_1,\ldots,J_{i-1})\) and the algorithm's state \(M_{i-1}\) right before stage \(i\)
share the same discrete distribution under \(\mathcal H_{i-1}\) and \(\mathcal H_i\). Conditioning
on any positive-probability outcome of \((J_1,\ldots,J_{i-1},M_{i-1})\), consider the auxiliary
experiment that generates the stage-\(i\) row \(X=(X(1),\ldots,X(b))\in\{0,1\}^b\) as independent
fair bits and \(J_i\in\{1,\ldots,b\}\) independently and uniformly. The state \(M\) after stage
\(i\) depends only on \(X\), the fixed past \((J_1,\ldots,J_{i-1},M_{i-1})\), and any fresh
internal randomness, so \(J_i\) is independent of \((X,M)\). Conditioning on \(X(J_i)=0\) or
\(X(J_i)=1\) reproduces the stage-\(i\) conditional law of \((M,J_i)\) under \(\mathcal H_{i-1}\)
or \(\mathcal H_i\), respectively, so Lemma~\ref{l:coordinate} bounds their total variation
distance by \(\sqrt{2(\ln 2)S/b}\).

From stage \(i+1\) onward, the remaining stream and subsequent algorithm updates (with fresh
randomness) depend only on the prefix \((J_1,\ldots,J_i)\) and state \(M\), with the same
distribution in both hybrids. The rest of the computation is therefore the same channel applied to
\((M,J_i)\) in \(\mathcal H_{i-1}\) and \(\mathcal H_i\), which cannot increase total variation
distance. Averaging over the common distribution of \((J_1,\ldots,J_{i-1},M_{i-1})\) yields
\(\operatorname{TV}(L_{i-1},L_i)\le\sqrt{2(\ln 2)S/b}\), where \(L_k\) denotes the final scalar
output law under \(\mathcal H_k\). By the triangle inequality,
\[
  \operatorname{TV}(L_0,L_{h-1})
    \le\sum_{i=1}^{h-1}\operatorname{TV}(L_{i-1},L_i)
    \le(h-1)\sqrt{2(\ln 2)S/b}.
\]

Now suppose that for \(1\le\gamma<\kappa\) and integers \(h,b\ge 2\) with \(\rho>\gamma\), a
randomized one-pass algorithm with at most \(2^S\) states reports a scalar \(\gamma\)-estimate
with probability at least \(2/3\) on every stream generated by the construction. Consider the
event that the reported estimate is at most \(\gamma\). Every scalar \(\gamma\)-estimate falls in
this event on every stream in the support of \(\mathcal H_0\) (which has radius \(1\)) and outside
it on every stream in the support of \(\mathcal H_{h-1}\) (which has radius at least
\(\rho>\gamma\)). Its probabilities under \(L_0\) and \(L_{h-1}\) therefore differ by at least
\(1/3\), so \(\operatorname{TV}(L_0,L_{h-1})\ge 1/3\). Combining this with the bound above and
squaring gives
\[
  S\ge\frac{b}{18(\ln 2)(h-1)^2}.
\]

\subsection{Logarithmic dimension and rational coordinates}
Let \(\delta\in(0,1)\) be a distortion parameter, to be chosen as a function of \(\gamma\), and
set \(\zeta=\delta/(2h+1)\). We map the tree-edge axes and \(u\) to fixed unit sign vectors in
\(\{\pm 1/\sqrt d\}^d\) whose distinct pairwise inner products have absolute value at most
\(\zeta\). For every integer \(b\ge 2\), such vectors exist in a positive perfect-square dimension
\[
  d=O_{h,\delta}(\log b).
\]
Indeed, for two independent uniform sign vectors in \(\{\pm 1/\sqrt d\}^d\), Hoeffding's
inequality bounds the probability that their inner product exceeds \(\zeta\) in absolute value by
\(2\exp(-d\zeta^2/2)\), so a union bound over the \(O_h(b^{2h-2})\) pairs of distinct axes
succeeds in dimension \(O_{h,\delta}(\log b)\). Rounding \(d\) upward to the next perfect square
increases it by at most a constant factor and makes all coordinates of the sign vectors rational.
We write \(A\) for the resulting linear map into \(\mathbb R^d\).

Let \(\mathcal I\) denote the set of tree-edge axes together with \(u\), so all unprojected points
lie in \(\mathbb R^{\mathcal I}\) with centers \(c_i(P),v(P)\) and contacts \(p_i(P)\) given by
Section~\ref{s:hard-chain}. Every unprojected stream point, and every difference between two such
points (or between a stream point and any center \(c_k(P)\) or \(v(P)\)), has at most
\(2h-1\le 2h+1\) nonzero coordinates on \(\mathcal I\). For any vector \(y\in\mathbb R^{\mathcal I}\)
with at most \(2h+1\) nonzero coordinates, bounding every off-diagonal inner product by \(\zeta\)
and applying Cauchy--Schwarz gives
\[
  \bigl|\|Ay\|^2-\|y\|^2\bigr|
    \le\zeta\Bigl(\sum_{k\in\mathcal I}|y_k|\Bigr)^2
    \le\zeta(2h+1)\sum_{k\in\mathcal I}y_k^2
    =\delta\|y\|^2.
\]

For every point \(x\) in the small stream,
\(\|Ax-Ac_h(P)\|^2\le(1+\delta)\|x-c_h(P)\|^2\le 1+\delta\), so the projected small stream fits in
a ball of radius \(\sqrt{1+\delta}\). For the projected contacts \(Ap_1,\ldots,Ap_h\) of the
selected path \(P\) in the large stream, using the weights \(a_1,\ldots,a_h\) from
Lemma~\ref{l:contact-chain} and the distortion bound on each difference \(p_i-p_j\) gives
\[
  \frac12\sum_{i,j=1}^h a_i a_j\|Ap_i-Ap_j\|^2
    \ge(1-\delta)\cdot\frac12\sum_{i,j=1}^h a_i a_j\|p_i-p_j\|^2
    =(1-\delta)\rho^2.
\]
By the weighted-variance identity, the left-hand side is a lower bound on
\(\sum_{i=1}^h a_i\|Ap_i-z\|^2\) for every center \(z\in\mathbb R^d\). Thus the projected large
stream has minimum enclosing radius at least \(\sqrt{1-\delta}\,\rho\).

Next we choose a rounding tolerance \(\xi>0\) and define
\[
  R_-=\sqrt{1+\delta}+\xi,\qquad R_+=\sqrt{1-\delta}\,\rho-\xi.
\]
Since \(\rho>\gamma\), by continuity we can choose \(\delta\in(0,1)\) and \(\xi>0\), depending
only on \(\gamma\), small enough that \(R_+>\gamma R_-\).

We round projected points in \(\mathbb R^d\) to integer multiples of a common rational mesh
spacing \(1/M\), where \(M=\lceil\sqrt d/\xi\rceil\), so each coordinate changes by at most
\(1/(2M)\le\xi/(2\sqrt d)\) and the Euclidean rounding error is at most \(\xi/2\). For the two
terminal endpoints \(c_h(P)\pm u\), we instead round \(Ac_h(P)\) and \(Au\) separately on this
mesh to \(\tilde c\) and \(\tilde u\) and take \(\tilde c+\tilde u\) and \(\tilde c-\tilde u\);
each rounded endpoint still lies on the same mesh and has Euclidean error at most \(\xi\) from
\(A(c_h(P)\pm u)\), while \(\tilde c\) is their exact midpoint. Perturbing every point of a finite
set by at most \(\xi\) changes its minimum enclosing radius by at most \(\xi\) by the triangle
inequality. The rounded small stream therefore has minimum enclosing radius at most \(R_-\), while
the rounded large stream has minimum enclosing radius at least \(R_+\). Because rounding is a
fixed deterministic transformation of the stream, the hybrid proof applies verbatim: using the
event that the estimate is at most \(\gamma R_-\) again gives a probability difference of at least
\(1/3\), and hence the same lower bound \(S\ge b/(18(\ln 2)(h-1)^2)\).

All unprojected stream points (including \(c_h(P)\)) have norm at most \(2\) and coordinates drawn
from a fixed finite set depending only on \(h\). Any two distinct unprojected points therefore
have distance bounded below by a positive constant depending only on \(h\), while all pairwise
distances are at most \(4\). Because \(c_h(P)\pm u\) are the only unprojected points with nonzero
\(u\)-coordinate (hence distinct from each other and from all other points, including \(c_h(P)\)),
and all remaining points use one deterministic rounding map on \(Ax\), equal unprojected points
remain equal after rounding and cannot introduce small positive distances. The sparse distortion
bound preserves the upper and lower bounds on positive distances, and choosing \(\xi\) small enough
(still depending only on \(\gamma\)) preserves them after rounding, so the spread remains bounded
by a constant depending only on \(\gamma\). Moreover, every projected point and \(Au\) have
\(O(1)\) norm, so every rounded coordinate has denominator dividing \(M=O_\gamma(\sqrt d)\) and
numerator of magnitude \(O(M)\), using \(O_\gamma(\log d)\) bits.

Before padding, the stream contains \(3+\sum_{j=1}^{h-1}b^j\) points (counting stages
\(i=h-1,\ldots,1\) plus the three terminal points). We choose the largest integer \(b\) for which
this count is at most \(N\); for sufficiently large \(N\), we have \(b\ge 2\) and
\[
  b=\Theta_h(N^{1/(h-1)}).
\]
To pad the stream to length \(N\), we append copies of the rounded terminal center \(\tilde c\).
Because \(\tilde c\) is the exact midpoint of the rounded terminal pair \(\tilde c\pm\tilde u\),
every ball containing that pair already contains \(\tilde c\), so padding leaves the minimum
enclosing radius, spread bound, and coordinate precision unchanged. Since \(h\) depends only on
\(\gamma\), substituting \(b=\Theta_h(N^{1/(h-1)})\) yields \(d=O_\gamma(\log N)\), coordinate
bit length \(O_\gamma(\log\log N)\), and \(S=\Omega_\gamma(N^{1/(h-1)})\), hence
\(S\ge N^{\Omega_\gamma(1)}\) for sufficiently large \(N\). Querying after all \(N\) arrivals
proves Theorem~\ref{t:hard}, and since all \(N\) points lie in the first full window, the
sliding-window lower bound follows.

\section{A fully dynamic data structure}\label{s:dynamic}
The streaming algorithms discard most of the input. A fully dynamic data structure may instead
store every current point, but it must avoid rescanning the entire set after a deletion. Our
solution replaces a small set of boundary points by an average over a constant fraction of a group.
After a preliminary trimming step, every such average remains useful even when an adversary deletes
the points with the greatest influence on it. Convex combinations preserve this property without
accumulating an error at every level of the data structure.

\begin{theorem}\label{t:dynamic}
For every \(\e\in(0,1]\), there is a deterministic data structure that maintains a
\((\kappa+\e)\)-approximate enclosing ball for a fully dynamic set of points in \(\mathbb R^d\)
using \(O(dn)\) space and \(O(d\e^{-3}\log n)\) worst-case update time, where \(n\) is the current
number of points. All guarantees hold against arbitrary adaptive update sequences.
\end{theorem}

Occurrences carry distinct identifiers, so coincident points can be inserted and deleted
independently; a deletion specifies a current occurrence, and when the set is empty the structure
reports the origin and radius \(0\). The construction and analysis are deterministic.

\subsection{A summary that tolerates deletions}
We set two internal accuracy parameters
\[
  \delta=\e/32,\qquad \beta=\delta/256,
\]
reserving \(\delta\) for the approximation subroutines and \(\beta\) for the fraction of a group
that may be deleted while its summary remains valid. For a nonempty group \(A\) of \(M=|A|\)
occurrences, we set \(\ell=\lceil M/8\rceil\) for the number of points removed in each of two
trimming steps.

\begin{lemma}[Trimming before averaging]\label{l:trim}
For \(\e\in(0,1]\) and a nonempty group \(A\) of \(M=|A|\) occurrences in \(\mathbb R^d\), let
\(o\in\mathbb R^d\) be a coordinatewise median of \(A\) (in each coordinate \(r\), at least \(M/2\)
occurrences \(x\in A\) satisfy \(x_r\le o_r\) and at least \(M/2\) satisfy \(x_r\ge o_r\)). Let
\(Q\subseteq A\) consist of the occurrences remaining after \(\ell\) farthest occurrences from
\(o\) are removed, so that \(|A\setminus Q|=\ell\) and \(\|x-o\|\le\|y-o\|\) for all \(x\in Q\)
and \(y\in A\setminus Q\). Suppose that for \(z\in\mathbb R^d\) and \(R\ge 0\), the ball \(B(z,R)\)
contains all but at most \(\beta M\) occurrences of \(A\). Then for every \(\ell\)-subset
\(D\subseteq Q\),
\[
  \frac{1}{\ell}\sum_{x\in D}\|x-z\|^2\le(1+\delta)R^2.
\]
\end{lemma}
\begin{proof}
Let \(G=A\cap B(z,R)\). In each coordinate, at least \(M/2\) occurrences of \(A\) lie on the side
of \(o\) away from \(z\) (ties included). Removing the at most \(\beta M\) occurrences outside
\(B(z,R)\) leaves at least \((1/2-\beta)M\) such occurrences in \(G\) for every coordinate. Summing
over all coordinates gives
\[
  (1/2-\beta)M\|o-z\|^2
    \le\sum_{x\in G}\|x-z\|^2
    \le MR^2,
\]
since \(|G|\le M\) and every \(x\in G\) satisfies \(\|x-z\|\le R\). Because \(\beta\le 1/4\), we
obtain \(\|o-z\|\le 2R\), so every occurrence of \(G\) lies within \(3R\) of \(o\). At most
\(\beta M\le\ell\) occurrences of \(A\) lie farther than \(3R\) from \(o\), so removing the
\(\ell\) farthest occurrences leaves every point of \(Q\) within \(3R\) of \(o\) and hence within
\(5R\) of \(z\).

In an average over \(D\), at most \(\beta M\) terms exceed \(R^2\), and each such term is at most
\(25R^2\). Using \(\ell\ge M/8\) and \(\beta=\delta/256\), the excess satisfies
\[
  \frac{1}{\ell}\sum_{x\in D}\|x-z\|^2-R^2
    \le\frac{24\beta M}{\ell}R^2
    \le 192\beta R^2
    \le\delta R^2.
\]
Adding \(R^2\) proves the lemma.
\end{proof}

The second trimming step converts this average bound into a covering ball. A node receives its
group of occurrences and the quadratics constructed by its ancestors. Its optimization problem
contains those inherited quadratics together with the average squared-distance function over every
\(\ell\)-subset of \(Q\). This family is implicit: to find a maximizing member at a trial center,
we select the \(\ell\) farthest occurrences of \(Q\), compute their mean and variance, and compare
the resulting value with the inherited quadratics. If the inherited list has length \(j\),
deterministic linear-time selection implements this oracle in \(O(d(M+j))\) operations.

\begin{algorithm}[htb]
\caption{Constructing one internal summary}\label{alg:dynamic-summary}
\algio{A group \(A\) in \(\mathbb R^d\) of at least two occurrences with distinct identifiers, a
list of inherited quadratics \(v\mapsto s^2+\|v-c\|^2\) with \(s^2\ge 0\), and tolerance
\(\delta\in(0,1]\).}
      {A quadratic and a residual group to pass to the next level.}
\begin{steps}
\item Compute the coordinatewise median of \(A\) given in each coordinate by the
      \(\lceil |A|/2\rceil\)-th smallest value. Set aside the \(\lceil |A|/8\rceil\) occurrences
      of \(A\) farthest from this median (breaking distance ties by ascending identifier), and call
      the remaining group \(Q\).
\item Apply Lemma~\ref{l:quadratics} with tolerance \(\delta\) to the inherited quadratics and all
      average squared-distance functions over \(\lceil |A|/8\rceil\)-subsets of \(Q\), using the
      selection oracle above (evaluating at \(v\) via the \(\lceil |A|/8\rceil\) occurrences of
      \(Q\) farthest from \(v\), breaking distance ties by ascending identifier, and retaining the
      first maximizer among the inherited quadratics followed by this subset quadratic). Initialize
      with the first inherited quadratic if one is present, or with the average squared-distance
      function over the \(\lceil |A|/8\rceil\) occurrences of \(Q\) of smallest identifier
      otherwise.
\item Let \(c\) be the center of the returned quadratic. Set aside the \(\lceil |A|/8\rceil\)
      occurrences of \(Q\) farthest from \(c\) (breaking distance ties by ascending identifier).
\item Return the quadratic and the union of the two groups set aside.
\end{steps}
\end{algorithm}

All selections break ties by identifier, making the construction deterministic.

For tolerance \(\delta\in(0,1]\), we index the successive nonempty summaries from \(0\) in order
from the root. There are \(m\ge 0\) internal summaries \(0\le i<m\), each constructed by
Algorithm~\ref{alg:dynamic-summary} with tolerance \(\delta\) on a group \(A_i\) of \(|A_i|\ge 2\)
occurrences with distinct identifiers and inherited list \(\{g_j:0\le j<i\}\), optionally followed
at \(i=m\) by a leaf summary on a nonempty group \(A_m\) of occurrences with distinct identifiers.
The leaf summary is constructed by Algorithm~\ref{alg:quadratic} (Lemma~\ref{l:quadratics}) with
tolerance \(\delta\) on \(\{g_j:0\le j<m\}\) together with the singleton functions
\(v\mapsto\|v-x\|^2\) for \(x\in A_m\). For summary \(i\), we write
\(g_i(v)=s_i^2+\|v-c_i\|^2\) (\(s_i\ge 0\)) for the mean--variance representation returned by
Lemma~\ref{l:quadratics}. At each internal summary \(i<m\), with \(\ell_i=\lceil|A_i|/8\rceil\),
post-median group \(Q_i\), second set-aside group \(R_{2,i}\subseteq Q_i\), and residual \(E_i\),
every occurrence in \(A_i\setminus E_i=Q_i\setminus R_{2,i}\) lies within \(\sqrt{1+\delta}\,s_i\)
of \(c_i\): its squared distance is at most the average
\(\ell_i^{-1}\sum_{y\in R_{2,i}}\|y-c_i\|^2\) of the \(\ell_i\) largest squared distances in
\(Q_i\), which Lemma~\ref{l:quadratics} bounds by \((1+\delta)s_i^2\). At a nonempty leaf \(A_m\),
every \(x\in A_m\) similarly satisfies \(\|x-c_m\|\le\sqrt{1+\delta}\,s_m\). Moreover, for every
ancestor \(j<i\), the stopping guarantee of Lemma~\ref{l:quadratics} gives
\begin{equation}\label{eq:dynolder}
  g_j(c_i)=s_j^2+\|c_i-c_j\|^2\le(1+\delta)s_i^2,
\end{equation}
because every inherited quadratic belongs to the optimized family. The first trimming step makes
the quadratics tolerate deletions, and the second provides a covering ball for the points left at
the node.

\subsection{A hierarchy of summaries}\label{s:dynamic-hierarchy}
We first describe the information maintained by the hierarchy; scheduled rebuilding will implement
it within the claimed worst-case bound. Each internal node stores a snapshot of a group, its
summary, and the residual group passed to its child. We fix \(\delta\in(0,1]\) and assign each
inserted occurrence a fresh identifier so all current and stored occurrences have distinct
identifiers. The root group is a snapshot of the entire current set at its snapshot time. Given a
snapshot \(A\), an internal node either builds its summary quadratic and initial residual via
Algorithm~\ref{alg:dynamic-summary} (when \(|A|\ge 2\)) or passes \(A\) directly as its initial
residual with no new quadratic; when a depth summary threshold is imposed, it passes \(A\) directly
if and only if \(|A|\) is below that threshold.

New occurrences pass to the child of every existing internal node. At any later time, the current
incoming group at a node consists of the surviving members of \(A\) together with the current
occurrences inserted after its snapshot, and the node passes to its child the surviving members of
its initial residual together with those post-snapshot occurrences, so trimmed or deleted ancestor
occurrences never reappear in descendant snapshots. Deleted occurrences are removed from the
current input, while an old quadratic on \(A\) is retained as long as at most \(\beta|A|\)
occurrences of \(A\) have been deleted.

The terminal group is the current incoming group at the leaf (equal to the entire current set when
there are no internal nodes) and has size within a terminal capacity small enough to solve directly
after every update. At a nonempty leaf, we apply Lemma~\ref{l:quadratics} with tolerance \(\delta\)
to its current singleton squared-distance functions \(v\mapsto\|v-x\|^2\) and all inherited
quadratics, initializing with the first inherited quadratic if one is present or the
smallest-identifier leaf singleton otherwise, and breaking oracle ties by inherited-list order and
then ascending identifier. The resulting ball, expanded by \(\sqrt{1+\delta}\), covers every
current leaf occurrence; an empty leaf contributes no summary quadratic and no ball. Whenever an
ancestor summary changes, its descendants use the corresponding new inherited list, appending an
internal node's quadratic only when one was built. Thus a query always uses one consistent chain of
summaries ordered from the root through the internal summaries and, when the leaf is nonempty, the
leaf summary.

\begin{lemma}[Validity at the time of a query]\label{l:dyncertificate}
For \(\e\in(0,1]\) (with \(\delta=\e/32\) and \(\beta=\delta/256\)) and a finite current set of
occurrences in \(\mathbb R^d\), consider a consistent chain in which each internal summary was
built on a snapshot group of \(M\ge 2\) occurrences (where \(M\) may vary by node) and at most
\(\beta M\) of those occurrences have subsequently been deleted. Suppose new occurrences are passed
through every older summary and the leaf is computed on its current input. Then for every closed
ball \(B(z,R)\) (\(z\in\mathbb R^d\), \(R\ge 0\)) containing the current set and every summary
\(g_i\) in the chain,
\[
  g_i(z)\le(1+\delta)R^2.
\]
Moreover, the closed balls \(B(c_i,\sqrt{1+\delta}\,s_i)\) over the summaries in the chain, where
\(g_i(v)=s_i^2+\|v-c_i\|^2\) (\(s_i\ge 0\)), cover the current set.
\end{lemma}
\begin{proof}
Fix the query time and the containing ball \(B(z,R)\). At every internal node, Lemma~\ref{l:trim}
applies to its snapshot group because at most a \(\beta\) fraction has been deleted, bounding the
value at \(z\) of every subset average used to construct this node's quadratic by \((1+\delta)R^2\).
By induction, every inherited quadratic satisfies the same bound at \(z\), so their convex
combination does as well. At a nonempty leaf, every singleton comes from a current occurrence and
thus has value at most \(R^2\) at \(z\). Crucially, the induction takes convex combinations of
quantities with one common upper bound and never multiplies the loss by the depth.

For coverage, follow any current occurrence from the root. If it was present at a node's snapshot,
it is either covered by that node's ball or included in its residual group; if it arrived later, it
passes to the child. Repeating this step either finds a covering internal ball or reaches the
current leaf, whose ball covers the occurrence.
\end{proof}

We now bound the approximation factor of the reported ball. If the current set \(P\) is empty, the
structure reports the origin and radius \(0\). Otherwise \(P\) is nonempty, so the selected chain
contains \(h\ge 1\) summaries (if no internal node builds a quadratic, every occurrence of \(P\)
reaches the leaf). Let \(R_*=\rad(P)\) and \(S=\max_i s_i\). Applying Lemma~\ref{l:dyncertificate}
at an optimum center gives \(s_i^2\le(1+\delta)R_*^2\) for every \(i\), so
\(S\le\sqrt{1+\delta}\,R_*\). If \(S=0\), then \eqref{eq:dynolder} forces all centers \(c_i\) to
coincide at a point \(c\), and Lemma~\ref{l:dyncertificate} implies \(P\subseteq\{c\}\), so
\(B(c,0)\) is exact.

When \(S>0\), \eqref{eq:dynolder} implies the hypothesis of Lemma~\ref{l:perturbed} with parameter
\(\delta\) (since \(1+\delta\le(1+\delta)^2\)) and bounds the center diameter by
\(\sqrt{1+\delta}\,S\le 2S\). Applying Lemma~\ref{l:decode} to the expanded balls
\(B(c_i,(1+\delta)s_i)\) (which contain \(B(c_i,\sqrt{1+\delta}\,s_i)\) and thus cover \(P\)) with
scale \(S\) and tolerance \(\delta\) produces a ball \(B(v,R_{\mathrm{out}})\) enclosing \(P\) with
\[
  R_{\mathrm{out}}
    \le\left(\kappa+2\delta+\frac{2\delta+\delta^2}{4(\kappa-1)}\right)S.
\]
Since \(\delta=\e/32\le 1/32\) and \(\kappa=2/\sqrt{\mathrm e}>6/5\), we have \(\kappa-1>1/5\) and
\[
  2\delta+\frac{2\delta+\delta^2}{4(\kappa-1)}
    <\left(2+\frac54\left(2+\frac1{32}\right)\right)\delta
    <6\delta.
\]
Combining this with \(S\le\sqrt{1+\delta}\,R_*\), the concavity bound
\(\sqrt{1+\delta}\le 1+\delta/2\), and \(\kappa<2\) gives
\[
  R_{\mathrm{out}}
    \le(\kappa+6\delta)S
    \le(\kappa+6\delta)\sqrt{1+\delta}\,R_*
    \le(\kappa+8\delta)R_*
    \le(\kappa+\e)R_*.
\]

\subsection{Worst-case updates by scheduled rebuilding}\label{s:schedule}
The remaining task is to build each consistent chain before it is needed. A node's summary
survives many future deletions, allowing us to build it several periods before its first query so
its children can use it while an older chain still answers queries.

\paragraph*{Capacities and periods.}
We first fix a power-of-two capacity \(U=2^k\) (\(k\ge 0\)) bounding the number of current
occurrences. Numbering depths from \(0\), we set the capacity at depth \(i\) to \(M_i=U/2^i\) and
define the terminal threshold
\[
  D_U=\max\{256/\beta,\ 16\lceil\log_2(U+2)\rceil\},
\]
which keeps the leaf small enough for direct computation and ensures that the inherited list fits
within every internal capacity. We let the leaf depth \(L\) be the first depth with \(M_L\le D_U\).
For each internal depth \(0\le i<L\), we define the integer period
\[
  p_i=2^{\lfloor\log_2(\beta M_i/64)\rfloor},
\]
so that
\[
  \beta M_i/128<p_i\le\beta M_i/64.
\]
Because consecutive capacities halve, consecutive internal periods satisfy \(p_{i+1}=p_i/2\)
whenever \(i+1<L\), and since \(M_i>256/\beta\), every internal period satisfies \(p_i\ge 4\).

\begin{figure}[htb]
\centering
\begin{tikzpicture}[x=.98cm,y=.68cm,font=\small]
\draw[->,black!55] (0,-.8)--(10.3,-.8);
\draw[black!55] (0,-.73)--(0,-.88);
\node[below,font=\footnotesize] at (0,-.9) {\(a-4p\)};
\draw[black!55] (2,-.73)--(2,-.88);
\node[below,font=\footnotesize] at (2,-.9) {\(a-3p\)};
\draw[black!55] (4,-.73)--(4,-.88);
\node[below,font=\footnotesize] at (4,-.9) {\(a-2p\)};
\draw[black!55] (6,-.73)--(6,-.88);
\node[below,font=\footnotesize] at (6,-.9) {\(a-p\)};
\draw[black!55] (8,-.73)--(8,-.88);
\node[below,font=\footnotesize] at (8,-.9) {\(a\)};
\draw[black!55] (10,-.73)--(10,-.88);
\node[below,font=\footnotesize] at (10,-.9) {\(a+p\)};
\node[anchor=east] at (-.15,2.2) {parent};
\node[anchor=east] at (-.15,1.2) {first child};
\node[anchor=east] at (-.15,.2) {second child};
\fill[teal!65!black] (0,2) rectangle (2,2.4);
\draw[densely dashed,black!60] (2,2.2)--(8,2.2);
\fill[teal!20] (8,2) rectangle (10,2.4);
\draw[teal!65!black] (8,2) rectangle (10,2.4);
\fill[teal!65!black] (4,1) rectangle (5,1.4);
\draw[densely dashed,black!60] (5,1.2)--(8,1.2);
\fill[teal!20] (8,1) rectangle (9,1.4);
\draw[teal!65!black] (8,1) rectangle (9,1.4);
\fill[teal!65!black] (5,0) rectangle (6,.4);
\draw[densely dashed,black!60] (6,.2)--(9,.2);
\fill[teal!20] (9,0) rectangle (10,.4);
\draw[teal!65!black] (9,0) rectangle (10,.4);
\node[above,font=\footnotesize] at (1,2.45) {build};
\node[above,font=\footnotesize] at (5,2.45) {ready};
\node[above,font=\footnotesize] at (9,2.45) {serve};
\draw[->,black!50] (2.05,2.05)--(3.95,1.25);
\draw[->,black!50] (2.05,2.02)--(4.95,.25);
\end{tikzpicture}
\caption{Timing of a parent record with period \(p\) and serving interval \([a,a+p)\) together with
its two child intervals. Dark intervals perform construction, light intervals serve queries, and
dashed segments retain a completed record until service. The parent finishes before either child
takes its snapshot, and both children use the same parent even though both finish before it starts
serving.}
\label{fig:dynamic-schedule}
\end{figure}
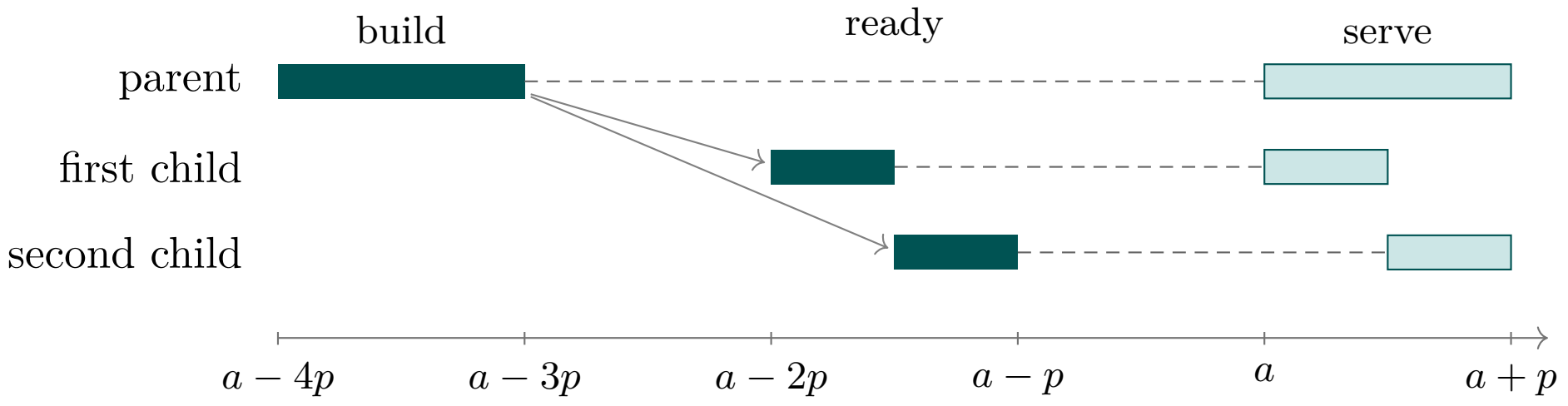

At each internal depth \(i<L\), we partition integer times into aligned half-open intervals
\([a,a+p_i)\) where \(a\) is an integer multiple of \(p_i\); a nonnegative time denotes the state
after that many updates. For a serving interval \([a,a+p_i)\), we construct its record from the
snapshot at time \(s=a-4p_i\) during the \(p_i\) updates \(s,\ldots,s+p_i-1\), so it is ready by
\(a-3p_i\). When the child depth \(i+1\) is also internal, \([a,a+p_i)\) is partitioned into two
aligned child intervals whose snapshots occur at \(a-2p_i\) and \(a-3p_i/2\), both strictly after
\(a-3p_i\). Thus each parent summary is ready strictly before either child takes its snapshot
(Figure~\ref{fig:dynamic-schedule}).

\paragraph*{The input of a record.}
The root snapshot is the entire current set at its snapshot time (empty at times \(t\le 0\), with
updates indexed \(t=1,2,\ldots\)). At an internal depth \(i\) with snapshot \(A\), if
\(|A|<M_i/4\) we build no quadratic and set the initial residual \(E=A\); otherwise we run
Algorithm~\ref{alg:dynamic-summary} on \(A\), the inherited list, and tolerance \(\delta\),
appending the new quadratic to the inherited list and setting \(E\) to the returned residual. We
retain the snapshot time \(s\). At any later time \(u\) when a child snapshot or direct-leaf query
needs the residual, it consists of the surviving members of \(E\) together with all occurrences
inserted during \((s,u]\) that are still current at \(u\). Because every insertion receives a fresh
identifier, these two parts are disjoint.

We verify the capacity and deletion invariants. Assume a record at internal depth \(i\) serving
\([a,a+p_i)\) (with snapshot time \(s=a-4p_i\)) has snapshot \(|A|\le M_i\). In the direct-pass
case (\(|A|<M_i/4\)), \(|E|<M_i/4\); when a quadratic is built (\(|A|\ge M_i/4\)), \(E\) is the
union of two disjoint \(\lceil|A|/8\rceil\)-subsets, so
\[
  |E|=2\lceil|A|/8\rceil\le M_i/4+2.
\]
For any child snapshot at \(u=b-4p_{i+1}\) serving \([b,b+p_{i+1})\subseteq[a,a+p_i)\) (when
\(i+1<L\)) or any direct-leaf query at \(u=q\in[a,a+p_i)\) (when \(i+1=L\)), we have
\(s\le u\le s+5p_i\), so at most \(5p_i\) insertions arrive after \(s\). Using
\(p_i\le\beta M_i/64\), \(\beta\le 1/8192\), and \(M_i>256/\beta\), the resulting child snapshot or
direct-leaf input has at most
\[
  M_i/4+2+5p_i\le M_i/2=M_{i+1}
\]
occurrences. Induction from the root proves every snapshot capacity bound.

Moreover, any internal record that builds a quadratic satisfies \(|A|\ge M_i/4\). At any query time
\(q\in[a,a+p_i)\) it serves, its age \(q-s\) is at most \(5p_i\), so the number of deletions since
\(s\) is at most
\[
  5p_i\le 5\beta M_i/64\le\beta|A|.
\]
Each current child was built with the parent of its own aligned interval, so
Lemma~\ref{l:dyncertificate} applies to the selected chain at every query time.

\paragraph*{Obtaining a snapshot without a long update.}
We maintain one global doubly linked list of current occurrence entries in insertion order,
together with an update log. Each entry stores its coordinates, birth time, and (once deleted)
death time. An internal snapshot scans its parent's immutable initial residual and the log entries
between the parent's snapshot and its own snapshot; birth and death times determine membership at
the snapshot time even when the scan runs over later updates. Saving the log endpoints at launch
suffices. Since the parent capacity is \(2M_i\) and the intervening log has at most
\(5p_{i-1}/2=O(\beta M_i)\) entries, collecting the child's input takes \(O(dM_i)\) operations.

Root snapshots require a slightly different rule because the current list changes during
collection. At snapshot time, we save a forward cursor at the head of the list and record the
largest current insertion identifier. The scan copies entries forward up to that identifier. If a
snapshot member is deleted before the cursor passes it, the deletion appends that entry to the
snapshot buffer before unlinking it (advancing the cursor to the next current entry if the deleted
entry is the cursor itself). Birth time and the last identifier passed by the scan distinguish
uncopied snapshot members from post-snapshot insertions and already copied entries. Every
occurrence present at the snapshot is therefore copied once. Since only a constant number of
incomplete root collections coexist, this adds \(O(d)\) time per update.

We use the first half of a record's construction period to collect its snapshot and the second half
to compute its summary and residual. The inherited quadratics are already available, and selection,
coordinate medians, and the iterations of Lemma~\ref{l:quadratics} can all be paused between
arithmetic operations because their input buffers are immutable after collection.
Algorithm~\ref{alg:dynamic-update} summarizes one update at a fixed capacity.

\begin{algorithm}[htb]
\caption{One update with a fixed capacity}\label{alg:dynamic-update}
\algio{An insertion or deletion, the current integer time \(t\), and the state (current list,
retained entries, log, and schedules at all internal depths) for power-of-two capacity \(U\) and
\(\e\in(0,1]\) (\(\delta=\e/32\)).}
      {The updated state and an enclosing ball.}
\begin{steps}
\item Apply the update to the current list and the log. Before unlinking a deleted entry, preserve
      it in each incomplete root snapshot that still needs it.
\item At every internal depth \(i\) where \(t\) is a multiple of \(p_i\), launch the record whose
      snapshot time is \(t\). Attach the already completed parent for its serving interval (at
      non-root depths), and save the required list, residual, and log cursors.
\item Give each internal depth its fixed construction allowance and its fixed allowance for
      retiring expired buffers (retaining log entries and deleted entries within six root periods
      or still referenced). Complete collection in the first half-period and summary computation in
      the second.
\item Select at each internal depth the completed record whose aligned interval contains \(t\).
      Recover the direct leaf from the surviving members of the deepest selected record's residual
      and the current intervening insertions (or use the entire current set if the root is a leaf).
\item If the current set is empty, store and return the origin and radius \(0\). Otherwise, if the
      leaf is nonempty, apply Lemma~\ref{l:quadratics} with tolerance \(\delta\) to its singleton
      functions and inherited quadratics (an empty leaf adds no ball). For the summaries
      \((c_i,s_i)\) in the selected chain, let \(S=\max_i s_i\). If \(S=0\), store and return the
      common center \(c_i\) and radius \(0\). If \(S>0\), enclose the expanded balls
      \(B(c_i,(1+\delta)s_i)\) using Lemma~\ref{l:decode} with scale \(S\) and tolerance \(\delta\),
      and store and return the resulting center and radius.
\end{steps}
\end{algorithm}

\paragraph*{Worst-case update time and space.}
Building an internal record takes \(O(d\delta^{-2}M_i)\) operations across snapshot
collection, both trimming steps, and the oracle calls (the inherited list has length
\(O(\log U)\), which is absorbed by \(M_i>D_U\)). Consecutive constructions at depth \(i\) start
\(p_i>\beta M_i/128\) updates apart, so assigning \(O(d\delta^{-2}/\beta)\) operations per
update at each of the \(O(\log U)\) internal depths finishes both halves before their deadlines.

Leaf recovery, leaf summarization, and Lemma~\ref{l:decode} take
\(O(d\delta^{-2}(\beta^{-1}+\log U))\) operations per update (when the root is a leaf,
its input size replaces \(D_U\)). Summing the internal construction allowances, leaf computation,
and enclosure computation and substituting \(\delta=\e/32\) and \(\beta=\delta/256\) gives
worst-case update time \(O(d\e^{-3}\log U)\).

At a fixed internal depth, a record is built for one period, waits for three periods, serves for
one period, and is retired over the next period, so only a constant number of records coexist at
each depth. Their buffers have size linear in \(M_i\). The geometric capacities sum to \(O(U)\),
including inherited lists and leaf workspace (when \(L=0\), the leaf input is just the current set
of size at most \(U\) and Lemma~\ref{l:quadratics} uses \(O(d)\) auxiliary space; when \(L\ge 1\),
\(D_U<U\)). We retain all log entries within six root periods and all entries referenced by a
current buffer; every retained deleted entry belongs to one of these two groups, so the total
number of retained entries and log entries is \(O(U)\). Freeing each retired record incrementally
over its retirement period takes no more time per update than construction. The total space is
therefore \(O(dU)\), and reclamation obeys the same update-time bound.

\paragraph*{Starting and changing the capacity.}
We start at capacity \(16\), where the root is a direct leaf and the empty structure is available
immediately. While serving at capacity \(U\), we launch a second schedule with capacity \(2U\) when
the current count reaches \(3U/4\), or with capacity \(U/2\) when it falls to \(U/4\) and \(U>16\).
We continue answering from the old schedule during startup and ignore further capacity triggers
until the new schedule is promoted. The new schedule launches only records whose snapshots occur at
or after its starting time and whose prescribed parents have completed.

Let \(t\) be the starting time and \(U'\) the new capacity. If the new root is a direct leaf, it is
available immediately. Otherwise the new root is internal with root period \(p\), and the least
aligned root endpoint \(a\in p\mathbb Z\) satisfying \(a\ge t+4p\) obeys \(t+4p\le a<t+5p\). Since
\(p_i\) divides \(p\) for every internal depth \(i\) and \(a\) is a multiple of \(p\), every
aligned interval \([b,b+p_i)\) with \(b\ge a\) has all ancestor intervals starting at or after
\(a\), so every ancestor takes its snapshot at or after \(a-4p\ge t\) and finishes before its
children take theirs. Induction down the hierarchy shows that the new schedule can serve at time
\(a\) and at all subsequent times, so at most \(5p+1\) updates suffice for startup.

Since an internal new root has \(U'>256/\beta\), \(p\le\beta U'/64\), \(U'\le 2U\), and
\(\beta\le 1/8192\), the startup duration satisfies
\[
  5p+1<\beta U'/8\le\beta U/4\le U/32.
\]
Hence the old capacity remains valid throughout startup. At promotion time \(a\) (at most \(U/32\)
updates after \(t\)), the current count lies in \([23U/32,25U/32]\) after growth from \(3U/4\), or
in \([7U/32,9U/32]\) after shrinking from \(U/4\) with \(U>16\). At promotion, we stop launching
records in the old schedule. Both ranges lie at distance at least \(3U/32\) from the new schedule's
switching thresholds (\(3U'/4\) and, when \(U'>16\), \(U'/4\)). For \(U\ge 64\), we retire the old
schedule over the next \(U/64\) updates using \(O(d)\) reclamation time per update; for \(U<64\),
the constant-size old structure is released immediately. No next capacity switch can trigger before
retirement finishes. Whenever \(U>16\), the current count remains a constant fraction of the
capacities in use throughout startup and retirement, and at \(U=16\) storage is \(O(d)\). The
space and update-time bounds therefore hold with \(n\) in place of \(U\). Combined with the
approximation bound of Section~\ref{s:dynamic-hierarchy}, this proves Theorem~\ref{t:dynamic}.

\bibliographystyle{plainurl}
\bibliography{ref}

@inproceedings{expiry,
  author    = {Blank, Lotte and Cabello, Sergio and Hajiaghayi, Mohammad Taghi
               and Krauthgamer, Robert and Mahabadi, Sepideh and Nusser, Andr{\'e}
               and Phillips, Jeff M. and Sauer, Jonas},
  title     = {The Expiration Streaming Model: Diameter, {$k$}-Center, Counting, Sampling, and Friends},
  booktitle = {53rd International Colloquium on Automata, Languages, and Programming (ICALP)},
  series    = {LIPIcs},
  volume    = {374},
  pages     = {37:1--37:24},
  publisher = {Schloss Dagstuhl},
  year      = {2026},
  doi       = {10.4230/LIPIcs.ICALP.2026.37}
}

@article{dgim,
  author  = {Datar, Mayur and Gionis, Aristides and Indyk, Piotr and Motwani, Rajeev},
  title   = {Maintaining Stream Statistics over Sliding Windows},
  journal = {SIAM Journal on Computing},
  volume  = {31},
  number  = {6},
  pages   = {1794--1813},
  year    = {2002},
  doi     = {10.1137/S0097539701398363}
}

@misc{kim2020euclidean,
  author        = {Kim, Sang-Sub},
  title         = {Computing {Euclidean} {$k$}-Center over Sliding Windows},
  year          = {2020},
  eprint        = {2001.01035},
  archivePrefix = {arXiv},
  primaryClass  = {cs.CG},
  doi           = {10.48550/arXiv.2001.01035},
  url           = {https://arxiv.org/abs/2001.01035}
}

@inproceedings{bgghjm25,
  author    = {Banihashem, Kiarash and Giliberti, Jeff and Goudarzi, Samira
               and Hajiaghayi, MohammadTaghi and Jabbarzade, Peyman and Monemizadeh, Morteza},
  title     = {Dynamic Diameter in High-Dimensions against Adaptive Adversary and Beyond},
  booktitle = {Advances in Neural Information Processing Systems (NeurIPS)},
  volume    = {38},
  pages     = {104013--104044},
  year      = {2025},
  doi       = {10.52202/085713-3134}
}

@article{as,
  author  = {Agarwal, Pankaj K. and Sharathkumar, R.},
  title   = {Streaming Algorithms for Extent Problems in High Dimensions},
  journal = {Algorithmica},
  volume  = {72},
  number  = {1},
  pages   = {83--98},
  year    = {2015},
  doi     = {10.1007/s00453-013-9846-4}
}

@article{cp,
  author  = {Chan, Timothy M. and Pathak, Vinayak},
  title   = {Streaming and Dynamic Algorithms for Minimum Enclosing Balls in High Dimensions},
  journal = {Computational Geometry},
  volume  = {47},
  number  = {2},
  pages   = {240--247},
  year    = {2014},
  doi     = {10.1016/j.comgeo.2013.05.007}
}

@inproceedings{hmv,
  author    = {Halld{\'o}rsson, Magn{\'u}s M. and Matsakis, Nicolaos and Vesel{\'y}, Pavel},
  title     = {Streaming Diameter of High-Dimensional Points},
  booktitle = {33rd Annual European Symposium on Algorithms (ESA)},
  series    = {LIPIcs},
  volume    = {351},
  pages     = {58:1--58:10},
  publisher = {Schloss Dagstuhl},
  year      = {2025},
  doi       = {10.4230/LIPIcs.ESA.2025.58}
}

@inproceedings{wlt,
  author    = {Wang, Yanhao and Li, Yuchen and Tan, Kian-Lee},
  title     = {Coresets for Minimum Enclosing Balls over Sliding Windows},
  booktitle = {25th ACM SIGKDD International Conference on Knowledge Discovery and Data Mining (KDD)},
  pages     = {314--323},
  publisher = {ACM},
  year      = {2019},
  doi       = {10.1145/3292500.3330826}
}

@book{coverthomas,
  author    = {Cover, Thomas M. and Thomas, Joy A.},
  title     = {Elements of Information Theory},
  edition   = {Second},
  publisher = {Wiley-Interscience},
  year      = {2006},
  doi       = {10.1002/047174882X}
}

@inproceedings{bc,
  author    = {B{\u a}doiu, Mihai and Clarkson, Kenneth L.},
  title     = {Smaller Core-Sets for Balls},
  booktitle = {Proceedings of the Fourteenth Annual ACM-SIAM Symposium on Discrete Algorithms (SODA)},
  pages     = {801--802},
  publisher = {SIAM},
  year      = {2003},
  url       = {https://kenclarkson.org/coresets2.pdf}
}

@inproceedings{bhi,
  author    = {B{\u a}doiu, Mihai and Har-Peled, Sariel and Indyk, Piotr},
  title     = {Approximate Clustering via Core-Sets},
  booktitle = {Proceedings of the Thirty-Fourth Annual ACM Symposium on Theory of Computing (STOC)},
  pages     = {250--257},
  publisher = {ACM},
  year      = {2002},
  doi       = {10.1145/509907.509947}
}

\end{document}